\documentclass[10pt,letterpaper]{article}
\usepackage[T1]{fontenc}
\usepackage{amsmath,amsthm,amssymb,mathtools}
\usepackage[margin=1.05in]{geometry}
\usepackage{microtype,booktabs,array,needspace,enumitem,xcolor,fancyhdr}
\usepackage{algorithm,algpseudocode,placeins,tikz}
\usepackage[numbers,sort&compress]{natbib}
\definecolor{paperlink}{RGB}{0,0,114}
\usepackage[colorlinks=true,linkcolor=paperlink,citecolor=paperlink,urlcolor=paperlink]{hyperref}
\hypersetup{pdftitle={Uniform-Price Mechanism Design for AMMs with Optimal Volume Guarantees},pdfauthor={Jing Chen and Zhike Peng},pdfsubject={Uniform-price batch auctions with private quantities},bookmarksnumbered=true,bookmarksdepth=2,bookmarksopen=true,bookmarksopenlevel=1,linktoc=all}
\newcommand{\paperdoi}[1]{\mbox{doi: \href{https://doi.org/#1}{\nolinkurl{#1}}}}

\setlist{leftmargin=2em,itemsep=.2em,topsep=.3em}
\newtheorem{theorem}{Theorem}[section]
\newtheorem{lemma}[theorem]{Lemma}
\newtheorem{proposition}[theorem]{Proposition}
\theoremstyle{definition}\newtheorem{definition}[theorem]{Definition}
\newtheorem{example}[theorem]{Example}
\theoremstyle{remark}\newtheorem{remark}[theorem]{Remark}
\newcommand{\E}{\mathbb E}
\newcommand{\Prb}{\mathbb P}
\newcommand{\ind}{\mathbf 1}
\newcommand{\argmax}{\operatorname*{arg\,max}}

\newcommand{\qmax}{\bar q}
\newcommand{\qmin}{\underline q}
\newcommand{\optvol}{V^{*}}
\newcommand{\vpriv}{V^{*,0}}
\numberwithin{equation}{section}
\title{Uniform-Price Mechanism Design for AMMs\\with Optimal Volume Guarantees}
\author{Jing Chen \and Zhike Peng}
\date{}
\begin{document}
\maketitle
\thispagestyle{empty}
\begin{abstract}
\normalsize
An automated market maker (AMM) holds reserves in a liquidity pool against which users can trade. A uniform-price batch auction can combine this liquidity with direct buyer--seller matches, sending the remaining imbalance to the pool.

We study how much feasible trading volume such an auction must forgo to limit price manipulation and discourage quantity withholding. The pool's reserve product must not decrease after clearing. Users have private unit values or costs and private target quantities. We measure trading volume as the sum of all users' executed quantities and let~$V^*$ denote the greatest feasible volume on the submitted orders.

We construct a randomized uniform-price mechanism using consensus and certification. It computes prices from orders outside each potential trade and retains a trade only when its price is certified to agree with the uniform clearing price. The mechanism is feasible and satisfies ex-post individual rationality under truthful reporting and ex-post weak quantity incentive compatibility (WQIC) for every realization of its random seed. Under WQIC, at any fixed quantity report, misreporting one's limit price cannot beat the better of truthful limit-price reporting and zero utility; with a truthful unit value or cost, understating quantity cannot help. The mechanism's expected volume loss is~$V^*-\E V=O(\sqrt{\bar q V^*}+\bar q)$, where~$V$ is its executed volume and~$\bar q$ is the public upper bound on users' quantities.

We prove a matching lower bound: every uniform-price mechanism with these per-seed incentive and feasibility guarantees incurs expected loss~$\Omega(\sqrt{\bar q V^*})$ on worst-case profiles chosen independently of the random seed as~$V^*/\bar q$ grows. Thus our mechanism achieves the optimal worst-case order of volume loss in large markets.

By reusing market data across external-price calculations, we obtain the same guarantees using $O(N\log(N+1))$ exact arithmetic operations and comparisons for $N$ users.
\end{abstract}
\clearpage
\section{Introduction}

Automated market makers (AMMs) have become an important way to exchange digital assets on blockchain-based trading platforms. An AMM holds assets supplied by investors in a liquidity pool and uses a software rule to determine which trades the pool accepts. Users can buy from or sell to this pool without waiting for another user to submit a matching order. By making assets available for exchange in this way, AMMs provide the liquidity that supports decentralized exchanges such as Uniswap and Curve~\cite{ramseyer2024augmenting}.

The terms of these trades depend on how the pool processes incoming orders. In a constant-product AMM, a purchase removes one asset and adds enough of the other to preserve the reserve product under the usual fee-free rule. The changed reserves then raise the price faced by subsequent buyers. A trader can profit from this price movement by buying immediately before another user's purchase and selling immediately after it~\cite{canidio2023batching}. Thus the order in which trades reach the pool can affect what users receive.

Frequent batch auctions address this problem by collecting orders over a short interval and clearing them together at a uniform price. As Budish, Cramton, and Shim~\cite{budish2015arms} explain, traders responding to the same news within a batch compete on price instead of racing to trade first. Uniform pricing also gives traders a simple, verifiable form of price fairness. Every buyer pays the same price per unit that every seller receives, regardless of whose order arrived first.

A batch can match buyers and sellers directly, using the pool only for the remaining difference between executed purchases and sales. The same price applies whether a user's counterparty is another trader or the pool. To protect the pool, we require nonnegative final reserves and a reserve product at least as large as before clearing, following the batch designs of Canidio and Fritsch~\cite{canidio2023batching} and Ramseyer et al.~\cite{ramseyer2024augmenting}. Peng~\cite{peng2026uniform} calls this a liquidity-nondecreasing AMM. The mechanism can choose the uniform price and the net pool trade jointly within this constraint.

Uniform pricing does not, however, eliminate a trader's influence over the price. In multi-unit auctions, a buyer may benefit from demanding fewer units if doing so lowers the price paid on the remaining units~\cite{ausubel2014demand}. In our market, each user reports a quantity and a limit price. Changing either report can affect both the clearing price and the quantity traded. The exchange must therefore decide how to set the price and fill orders without rewarding price manipulation or quantity withholding.

An exchange can limit a trader's influence on the price by setting that price from other orders. But different traders may then face different prices. If the exchange insists on one price for the entire batch, how much trade must it forgo?

Much of the theory of AMM design asks which guarantees can coexist. Several impossibility results identify conflicts among desirable properties in different market models~\cite{ramseyer2024augmenting,li2027trilemma}. There are also constructive results, for example on protection against manipulation and arbitrage~\cite{chan2025amm,shi2026otter}. For an exchange that must choose a clearing rule, however, positive results that attain a provably optimal tradeoff are still scarce. Such a result requires both a mechanism with a quantitative guarantee and a matching impossibility bound under the same assumptions. Without both, an exchange cannot tell how much of the trade lost under a pricing or matching heuristic could be recovered by a better design.

We establish both bounds for trading volume in the private-quantity model of Peng~\cite{peng2026uniform}. Each user has a private unit value or cost and a private target quantity. Beyond that target, a buyer derives no further value and a seller faces a weakly higher marginal cost. Orders may be partially filled.

Our objective is \emph{total trading volume}, the sum of all users' allocations. A unit matched privately counts twice, once for each user, and a unit traded with the pool counts once. A welfare comparison that includes the pool requires valuing changes in the pool's inventory~\cite{peng2026uniform}. Volume lets us compare how much of the order book different mechanisms fill without assigning an external value to the pool's assets.

Niu and Parsons~\cite{niu2013maximizing} also motivate volume by its link to exchange revenue. At a fixed fee of $f$ per unit filled for each user, a batch of volume~$V$ would generate fee revenue~$fV$.

\Needspace{4\baselineskip}
Let~$V^*$ be the greatest volume attainable at a uniform price subject to the reported limit prices and quantities and the pool constraint. Can competition make the cost of truthful reporting small relative to~$V^*$? In McAfee's double auction for unit traders~\cite{mcafee1992dominant}, at most one efficient trade is lost. With private quantities, even a large market can lose much more. Let $\gamma=\bar q/\underline q$ be the ratio of the largest to the smallest admissible quantity. Under dominant-strategy incentive compatibility (DSIC) in both dimensions and individual rationality (IR), the worst-case fraction of~$V^*$ that can be guaranteed is only $O(1/\gamma)$~\cite{peng2026uniform}.

When full DSIC costs this much, it is useful to ask which deviations threaten the objective. Consider revenue in a single-item second-price auction~\cite{vickrey1961}. Raising any bid can only raise the second-highest bid or leave it unchanged, whereas lowering a bid can reduce revenue. Feldman and Shabtai~\cite{feldman2023underbidding} use no-underbidding conditions on bids to obtain revenue and welfare bounds in simultaneous second-price auctions. In repeated auctions, Kanoria and Nazerzadeh~\cite{kanoria2021learning} address the incentive to bid low to depress future reserve prices by learning each bidder's reserve from the bids of others.

For volume, the analogous concern is \emph{quantity} withholding. At fixed limit prices, a larger quantity report by a buyer or seller preserves every feasible allocation and hence cannot decrease~$V^*$. A smaller report can remove trading opportunities for both the user and potential counterparties. We therefore seek to make withholding unprofitable while preserving the usual incentive to report the true limit price.

Peng~\cite{peng2026uniform} formalizes this idea as \emph{weak quantity incentive compatibility} (WQIC). WQIC offers a practical alternative to two-dimensional DSIC. At the true quantity, WQIC and IR give the usual one-dimensional DSIC guarantee for the limit price. For the quantity itself the guarantee is one-sided. A user who reports the true limit price cannot gain by understating quantity. The two guarantees also interact. At any fixed quantity report, misreporting the limit price cannot beat the better of truthful limit-price reporting and zero utility. With all other orders fixed, WQIC and IR therefore rule out any profitable change to a user's own order unless that user overstates quantity. Overstatement can still pay.

The existing WQIC mechanism guarantees expected volume $\Omega((1+\log\gamma)^{-2})V^*-O(\bar q)$~\cite{peng2026uniform}. This guarantee deteriorates as the range of quantities widens. Even for fixed~$\gamma$, it leaves open whether an exchange must forgo a constant fraction of feasible trade in arbitrarily large markets. Can a uniform-price mechanism satisfying WQIC and IR fill nearly all feasible volume, and if so, how fast can the worst-case loss fraction vanish?

\paragraph{Contributions.}

We construct a uniform-price mechanism satisfying WQIC and IR and prove a matching lower bound on volume loss for every mechanism under the same requirements. As the \emph{market thickness} $V^*/\bar q$ grows, our mechanism loses at most an $O(\sqrt{\bar q/V^*})$ fraction of feasible volume in expectation, uniformly over~$\gamma$. Even at $\gamma=4$, no mechanism can improve this rate in the worst case. Thus we determine the optimal loss rate up to constant factors.
\begin{itemize}
\item \textbf{Near-optimal volume.} For every submitted profile, our mechanism satisfies
\begin{equation}\label{eq:intro-bound}
\E V\ge V^*-O(\sqrt{\bar q V^*}+\bar q)\,.
\end{equation}
Here $V$ denotes executed volume. Theorem~\ref{thm:upper} gives explicit constants. For each seed the mechanism is feasible and satisfies ex post IR and WQIC (Theorem~\ref{thm:economic}).
\item \textbf{A matching lower bound.} Every uniform-price mechanism satisfying these per-seed requirements incurs expected loss $\Omega(\sqrt{\bar q V^*})$ along a sequence of markets fixed before the seed is drawn. Pool access increases feasible volume by a constant fraction of $V^*$ on these markets (Theorem~\ref{thm:lower}).
\item \textbf{Efficient computation.} By reusing market data across price calculations, we achieve these guarantees with $O(N\log(N+1))$ exact arithmetic operations and comparisons and $O(N)$ storage records for $N$ users (Theorem~\ref{thm:time}).
\end{itemize}

Section~\ref{sec:related} reviews related work, and Section~\ref{sec:model} introduces the model. Section~\ref{sec:mechanism} presents the mechanism. Section~\ref{sec:guarantees} analyzes its feasibility, incentives, and expected trading volume. Section~\ref{sec:lower} establishes a matching lower bound on volume loss. Section~\ref{sec:algorithm} describes the implementation and analyzes its computational complexity.

\section{Related Work}\label{sec:related}
\subsection{Batch Trading with AMMs}
Uniform pricing has a long history in securities markets. In the nineteenth-century Paris Bourse described by Walras, a call auction set a single price for all trades in a given stock~\cite{kregel1995evolution}. In 1959, Milton Friedman proposed that all successful bidders in a U.S. Treasury auction pay the same price~\cite{treasury1992joint,friedman1960program}.

Budish, Cramton, and Shim~\cite{budish2014batch,budish2015arms} propose running uniform-price auctions at frequent intervals to reduce the advantage of arriving first. When an AMM joins the batch, the exchange must also decide how much of the imbalance between buyers and sellers the pool should absorb at the clearing price.

Canidio and Fritsch~\cite{canidio2023batching} pin down the pool's trade by equating its post-trade marginal price with the clearing price. The broader framework of Ramseyer et al.~\cite{ramseyer2024augmenting} requires each market maker's trading function to be nondecreasing across the batch. We adopt this condition for a constant-product pool. Requiring the reserve product to stay constant or increase leaves room to choose the pool's trade at a given price.

The choice affects how much of the order book can be filled. Niu and Parsons~\cite{niu2013maximizing} study how much buyers and sellers can trade with one another in a double auction. A pool can also fill orders that would otherwise go unmatched. Measuring the quantity executed for each user lets us account for both sources of liquidity.

\subsection{Incentives in AMM Markets}
How much of this liquidity users can access depends in part on the scope for strategic behavior. Chan, Wu, and Shi~\cite{chan2025amm} study how transaction ordering affects an AMM's guarantees against manipulation and arbitrage. Even when a batch clears at a uniform price, users can influence that price through their reported limit prices and quantities. We study the incentives to change these reports.

The cost of limiting manipulation depends on how we measure efficiency. Li, Shi, and Zhang~\cite{li2027trilemma} identify a tension between incentive compatibility, uniform pricing, and a local efficiency requirement governing which orders must trade. We study the corresponding market-wide question in a different model, asking how much of the total feasible volume a uniform-price mechanism can preserve under WQIC.

The payments available to the mechanism also matter. Otter~\cite{shi2026otter} uses compensating payments and redistributes surplus to provide incentives for users and block builders. In our model each user pays or receives exactly the uniform price times the quantity traded. The mechanism must therefore provide incentives through its choice of price and quantities.

\subsection{Double Auctions and Bilateral Trade}
The closest precedent is Peng~\cite{peng2026uniform}, who introduces the private-quantity model, WQIC, and the feasible-volume benchmark we adopt. Peng groups orders by size and handles private matches separately from pool trades. The private matching rule builds on the strongly budget-balanced double auction of Segal-Halevi, Hassidim, and Aumann~\cite{segalhalevi2016sbba}, in the trade-reduction tradition of McAfee~\cite{mcafee1992dominant}. We ask how much trade is possible when orders of different sizes can compete for both private and pool liquidity in the same batch.

Classical results on bilateral trade guide our analysis of markets with few traders. Myerson and Satterthwaite~\cite{myerson1983efficient} identify limits on efficient trade under private information, while Hagerty and Rogerson~\cite{hagerty1987} study the role of posted prices under dominant strategies. We ask how the option to trade with a pool changes the opportunities available to a buyer and a seller who would otherwise depend on each other.

With more traders, competition itself can help determine prices. In Vickrey's second-price auction~\cite{vickrey1961}, a competing bid sets the winner's payment. The challenge in a double auction is to use information from other traders to price multiple units on both sides of the market. Loertscher and Mezzetti~\cite{loertscher2021clock} address this problem through price adjustment in a double-clock auction. MUDA~\cite{segalhalevi2018muda} splits the market in two and uses each half to price trades in the other. This makes the price a trader faces independent of their report, but the two halves may trade at different prices.

\subsection{Consensus and Cross-Checking}
Can each trader still face a price set by others if the entire batch must clear at one price? This question connects uniform pricing to the work of Goldberg and Hartline~\cite{goldberg2003consensus} on consensus estimates. They show how shared randomness can help estimates agree even when they draw on slightly different information. We use this idea to coordinate the prices offered to different users.

Agreement also has to be checked. Ha and Hartline~\cite{ha2013consensus} compare estimates computed from different groups of participants to decide whom to serve. In our setting these decisions are linked. Declining to serve one buyer can leave a seller without a trading partner unless the pool can take the buyer's place.

\section{The Model}\label{sec:model}
We use the uniform-price model and WQIC definition of Peng~\cite{peng2026uniform}. We first describe the trades that users and the pool can make at a given price, then define the volume objective and the incentive requirements.

\subsection{Orders, Payments, and the AMM}
Users trade a divisible asset~$X$ for a numeraire~$Y$. Before orders arrive, the pool holds public reserves~$(x_0,y_0)>0$. The disjoint sets of buyers~$\mathcal B$ and sellers~$\mathcal S$ are public, with~$N=|\mathcal B|+|\mathcal S|$ users in total. Each user submits one order on their fixed side.

Buyer~$i$ has private type~$(b_i,q_i)$, where~$b_i$ is the value per unit up to a target of~$q_i$ units. Seller~$j$ has private type~$(s_j,q_j)$, where~$s_j$ is the cost per unit for the first~$q_j$ units. Their orders are $(\hat b_i,\hat q_i)$ and $(\hat s_j,\hat q_j)$, respectively. The first component of an order is its \emph{limit price} (\emph{limit} for short), namely the buyer's bid~$\hat b_i$ or the seller's ask~$\hat s_j$. Values, costs and limits lie in~$[0,\infty)$. Both targets and quantity reports lie in the public interval~$[\qmin,\qmax]$, with~$0<\qmin\le\qmax<\infty$ and~$\gamma=\qmax/\qmin$. Each seller has a public cost multiplier~$1\le\lambda_j<\infty$ for units beyond the target.

We follow Peng~\cite{peng2026uniform} in imposing a positive lower bound $\underline q$. Our main mechanism does not use $\underline q$, and its volume guarantee holds uniformly over all $0<\underline q\le\bar q$.
Given the public parameters, orders and a report-independent random seed, the mechanism selects a uniform price~$\pi\ge0$ and an allocation $z$. User~$k$'s allocation $z_k$ is the quantity executed for that user, with $0\le z_k\le\hat q_k$. Buyer~$i$ pays~$\pi z_i$ and seller~$j$ receives~$\pi z_j$. Their utilities at their true types are
\begin{equation}\label{eq:utilities}
u_i=b_i\min\{z_i,q_i\}-\pi z_i,\qquad
u_j=\pi z_j-s_jz_j-(\lambda_j-1)s_j(z_j-q_j)_+\,,
\end{equation}
where~$(a)_+=\max\{a,0\}$. Beyond the target, an extra unit is worth zero to the buyer and costs the seller~$\lambda_js_j$ to procure. A user who overstates quantity can therefore incur a loss. Individual rationality (IR) requires nonnegative true utility under truthful reporting.

Write $Q_B=\sum_{i\in\mathcal B}z_i$, $Q_S=\sum_{j\in\mathcal S}z_j$, and $d=Q_B-Q_S$. The pool sells $d$ units when $d>0$ and buys $-d$ units when $d<0$. At a candidate price~$p$, its final reserves are $(x,y)=(x_0-d,y_0+pd)$. Both must be nonnegative and satisfy
\begin{equation}\label{eq:pool}
(x_0-d)(y_0+pd)\ge x_0y_0\,.
\end{equation}
Let $\rho=y_0/x_0$ be the pool's spot price. For $p>0$, the reserve constraint gives the pool's sale and purchase capacities $a(p)$ and $c(p)$, respectively,
\begin{equation}\label{eq:caps}
-c(p)\le d\le a(p),\qquad a(p)=(x_0-y_0/p)_+,
\quad c(p)=(y_0/p-x_0)_+\,.
\end{equation}
These bounds ensure nonnegative final reserves. Above~$\rho$ the pool can only sell, and below~$\rho$ it can only buy. At~$\rho$ private trade must balance. At~$p=0$ we set~$a(0)=0$ and~$c(0)=+\infty$, since~\eqref{eq:pool} then reduces to~$d\le0$.

\paragraph{Feasibility.}
An allocation at price $\pi$ is \emph{feasible} if $0\le z_k\le\hat q_k$ for every user and $-c(\pi)\le Q_B-Q_S\le a(\pi)$. A feasible mechanism meets both requirements for every profile and seed.
\subsection{The Trading Volume Benchmark}
For mechanism~$M$, reports~$\hat{\mathbf t}$ and seed~$\omega$, trading volume is the total quantity executed for users,
\begin{equation*}
V=V_M(\hat{\mathbf t},\omega)=\sum_{k\in\mathcal B\cup\mathcal S}z_k=Q_B+Q_S\,.
\end{equation*}
A unit matched privately contributes two units to $V$, one for each user. A unit traded with the pool contributes one. This counts all user allocations without assigning a value to the pool's inventory.

To benchmark this objective, fix a profile~$R$ and treat its orders as truthful. At a uniform price~$p$, IR and the report caps allow a buyer to trade only if~$\hat b_i\ge p$ and a seller only if~$\hat s_j\le p$. Any allocation within these caps is individually rational for an accepting user. Write~$D(p)=\sum_{i\in\mathcal B}\hat q_i\ind\{\hat b_i\ge p\}$ and~$S(p)=\sum_{j\in\mathcal S}\hat q_j\ind\{\hat s_j\le p\}$ for accepting demand and supply. The maximum feasible IR volume at a positive price is
\begin{equation}\label{eq:volume}
F_R(p)=\min\{D(p)+S(p),\ 2D(p)+c(p),\ 2S(p)+a(p)\},\quad p>0\,.
\end{equation}
The first bound counts all accepting units. The other two account for the pool's limited ability to absorb excess supply or demand. Matching privately first and then using the pool up to capacity attains the minimum. At zero, the pool can buy all unmatched supply, so $F_R(0)=\min\{D(0)+S(0),2S(0)\}$. Our benchmark is
\begin{equation}\label{eq:benchmark}
V^*(R)=\max_{p\ge0}F_R(p)\,.
\end{equation}
For each seed, feasibility and IR on every profile imply~$V_M(\hat{\mathbf t},\omega)\le V^*(\hat{\mathbf t})$. Relative to the true types~$\mathbf t$, the loss decomposes as
\begin{equation*}
V^*(\mathbf t)-\E_\omega V
=\underbrace{V^*(\mathbf t)-V^*(\hat{\mathbf t})}_{\text{change due to reports}}
+\underbrace{V^*(\hat{\mathbf t})-\E_\omega V}_{\text{loss on submitted orders}}\,.
\end{equation*}
We seek the optimal worst-case order of the second term in $V^*(\hat{\mathbf t})$ and $\bar q$, subject to feasibility and the incentives below. The first term can have either sign. It is nonpositive if limits are truthful and nobody understates quantity, since every previously feasible IR trade remains possible. Appendix~\ref{app:true-volume} bounds it for general reports.

Appendix~\ref{app:benchmark} proves~\eqref{eq:volume} and attainment of $V^*(R)$, abbreviated $V^*$. With private matches alone the optimum is $V^{*,0}=\max_{p\ge0}2\min\{D(p),S(p)\}$, so $V^*-V^{*,0}$ measures the extra volume the pool makes feasible.

\subsection{Incentive Requirements}
The seed distribution may depend only on public parameters. We require IR and WQIC for every realization of the seed (ex post). Fix the seed $\omega$, the public parameters, all other reports, and user $k$'s true type $(v,q)$, with $v=b_k$ for a buyer and $v=s_k$ for a seller. Following Peng~\cite{peng2026uniform}, write $u_k(\hat v,\hat q\mid v,q)$ for this user's true utility when reporting $(\hat v,\hat q)$.
\begin{definition}[Weak quantity incentive compatibility]\label{def:wqic}
For every such choice, every $\hat v\in[0,\infty)$, and every legal quantity report, WQIC requires
\begin{align}
u_k(\hat v,\hat q\mid v,q)&\le\max\{u_k(v,\hat q\mid v,q),0\},&&\hat q\in[\qmin{},\qmax{}],\label{eq:unit}\\
u_k(v,\hat q\mid v,q)&\le u_k(v,q\mid v,q),&&\hat q\in[\qmin{},q].\label{eq:quantity}
\end{align}
Individual rationality requires $u_k(v,q\mid v,q)\ge0$.
\end{definition}
To see what WQIC and IR imply for a single user, hold all other orders fixed and allow $k$ to change both the limit and the quantity in the same order. At a fixed quantity report,~\eqref{eq:unit} allows a change of limit to avert a loss but never to turn it into a gain. For~$\hat q\le q$,~\eqref{eq:quantity} and IR bound the right side of~\eqref{eq:unit} by~$u_k(v,q\mid v,q)$. Thus $k$ cannot gain from any such deviation unless $\hat q>q$. Such overstatements can pay (Example~\ref{ex:overstatement}).

Full IC compares every deviation with truthful reporting. At an overstated quantity it need not imply the fixed-quantity comparison in~\eqref{eq:unit}.

\section{The Mechanism}\label{sec:mechanism}
The three steps of the mechanism are \emph{pricing}, \emph{matching}, and \emph{certification}.

In the pricing step, we look for a uniform price that supports a large volume of trade.

At that price, matching determines who would trade with whom and how much. We pair willing buyers and sellers in random priority order, then use the pool to fill any remaining orders up to its capacity.

Each of these trades is still tentative. In the certification step, we set aside the orders of the users involved in each trade and recompute the price. This external price must agree with the batch price, and the agreement must persist when the users return with orders that accept it, even at larger quantities. We execute only the trades that pass these checks.

Even a price that supports a large volume of trade can yield little if many trades fail certification. We therefore seek a pricing function that is likely to return the same price after we remove the orders involved in a trade.

Algorithm~\ref{alg:mechanism} describes our uniform-price mechanism. Its input is the order profile
\[
 R=\big((\hat b_i,\hat q_i)_{i\in\mathcal B},\,(\hat s_j,\hat q_j)_{j\in\mathcal S}\big).
\]
For repricing only, $R_{-A}$ sets $\hat q_k=0$ for $k\in A$ and ignores those limits, leaving the user sets fixed. Legal reports still satisfy $\hat q_k\in[\underline q,\bar q]$.

At the start of the batch we draw all random variables independently of one another and of the reports. The three steps share this seed $\omega$, including every call to \textsc{Pricing}. We introduce its components as needed. Write $\operatorname{Perm}(A)$ for the permutations of $A$.

\begin{algorithm}[htbp]
\caption{Uniform-price mechanism with AMM liquidity}\label{alg:mechanism}
\small
\begin{algorithmic}[1]
\Function{Clear}{$R$}
  \State $Z,U\overset{\mathrm{iid}}{\sim}\mathrm{Unif}[0,1),\quad s\gets 2^Z,\quad\phi\sim\mathrm{Unif}(0,1)$
  \State $\xi_k\overset{\mathrm{iid}}{\sim}\mathrm{Bernoulli}(1/2)\quad(k\in\mathcal B\cup\mathcal S)$
  \State $\sigma_B\sim\mathrm{Unif}(\operatorname{Perm}(\mathcal B)),\quad\sigma_S\sim\mathrm{Unif}(\operatorname{Perm}(\mathcal S))$
  \State $\omega\gets(s,U,\xi,\sigma_B,\sigma_S,\phi)$
  \If{$\min\{|\mathcal B|,|\mathcal S|\}\le1$}
    \State \Return \Call{OneSided}{$R,\phi$} \Comment{Section~\ref{sec:thin-rule}}
  \EndIf
  \State $(\pi,\cdot)\gets\Call{Pricing}{R,\omega}$ \Comment{Section~\ref{sec:core-selector}}
  \State $\mathcal T\gets\Call{Matching}{R,\pi,\omega}$ \Comment{Section~\ref{sec:trade-certificate}}
  \State $\mathcal T'\gets\Call{Certification}{R,\pi,\mathcal T,\omega}$ \Comment{Section~\ref{sec:trade-certificate}}
  \State \Return \Call{Execute}{$\pi,\mathcal T'$}
\EndFunction
\end{algorithmic}
\end{algorithm}
\FloatBarrier

\subsection{Pricing}\label{sec:core-selector}
Algorithm~\ref{alg:mechanism} chooses between two rules using only the public sets of buyers and sellers. With at least two buyers and at least two sellers, it uses the \emph{bilateral rule} described here and in Section~\ref{sec:trade-certificate}. Otherwise, private matches contribute at most $2\bar q$ to volume, so we can use the simpler \emph{one-sided rule} of Section~\ref{sec:thin-rule}.

To stabilize prices when orders are removed, we use shared random rounding in the spirit of Goldberg and Hartline~\cite{goldberg2003consensus}. For fixed~$\omega$, write $\pi=\Sigma(R)$ for the price $\Sigma(R;\omega)$ returned by \textsc{Pricing}.

\paragraph{Price selection.}
We score each price~$p\ge0$ by modifying the feasible volume~$F_R(p)$. The score~$J(p)$ uses weighted orders, capped pool capacities, and an adjustment~$\delta$ common to all prices.

Each order~$k$ receives weight $w_k=2\xi_k\hat q_k$, where the $\xi_k$ are independent fair bits. Its expected weight is therefore~$\hat q_k$. Weighted demand and supply at~$p$ are
\begin{equation*}
D_w(p)=\sum_{i\in\mathcal B}w_i\ind\{\hat b_i\ge p\},\qquad
S_w(p)=\sum_{j\in\mathcal S}w_j\ind\{\hat s_j\le p\}\,.
\end{equation*}

For scoring, we cap the pool's sale capacity~$a(p)$ at~$x_0-\varepsilon$ and its purchase capacity~$c(p)$ at~$H$, giving
\begin{equation*}
a_c(p)=\min\{a(p),x_0-\varepsilon\},\quad
c_c(p)=\min\{c(p),H\},\quad
\varepsilon=\min\{\bar q,x_0/2\},\quad H=4(N+1)\bar q\,,
\end{equation*}
with $a_c(0)=0$ and $c_c(0)=H$. The purchase cap~$H$ keeps $c_c(0)$ finite. The sale cap~$x_0-\varepsilon$ makes the score eventually constant and costs at most~$\bar q$ in feasible volume. Shifting the two pool bounds in~\eqref{eq:volume} by opposite amounts gives
\begin{equation}\label{eq:body-score}
J(p)=\min\{D_w(p)+S_w(p),\
2D_w(p)+c_c(p)-\delta,\
2S_w(p)+a_c(p)+\delta\}\,.
\end{equation}
Using the maximum feasible volume~$V^*(R)$ from~\eqref{eq:benchmark}, computed with the reported quantities and original pool capacities, we set
\begin{equation*}
\Sigma(R)=
\begin{cases}
\rho, & V^*(R)\le 64\bar q,\\[2pt]
\displaystyle\min\!\left(\argmax_{p\ge 0} J(p)\right), & V^*(R)>64\bar q.
\end{cases}
\end{equation*}
Appendix~\ref{app:price-selection} shows why a lowest maximizer exists and how it can fall between limits.

\paragraph{Price stability.}
For $V^*>64\bar q$, it remains to choose~$\delta$. Since each score differs from the feasible volume under the weights and caps by at most~$|\delta|$, keeping $|\delta|$ small limits the loss in weighted volume from maximizing~$J$.

To see how the adjustment stabilizes the price, restore a buyer of weight~$\beta>0$. The table gives the increments in the three terms of~$J(p)$ at any price~$p$ the buyer accepts.
\begin{center}
\begin{tabular}{@{}cccc@{}}
\toprule
Change in $\delta$ & $D_w(p)+S_w(p)$ & $2D_w(p)+c_c(p)-\delta$ & $2S_w(p)+a_c(p)+\delta$\\
\midrule
$0$ & $\beta$ & $2\beta$ & $0$\\
$+\beta$ & $\beta$ & $\beta$ & $\beta$\\
\bottomrule
\end{tabular}
\end{center}
Increasing~$\delta$ by~$\beta$ raises the score by exactly~$\beta$ at every price the buyer accepts. At a price the buyer rejects, the three increments are $0,-\beta,+\beta$, so the score increases by at most~$\beta$. The smallest maximizer of~$J$ therefore stays fixed if the buyer accepts it. For a seller of weight~$\beta$, decreasing~$\delta$ by~$\beta$ gives the same conclusion.

\paragraph{Randomized rounding.}
To keep the adjustment small while stabilizing prices, we round the imbalance~$C$, twice the difference between total buyer and seller weights. We use a randomly shifted grid with spacing~$2\Delta$. Let~$\Theta$ be the grid point nearest to~$C$, breaking ties to the right, and set $\delta=(C-\Theta)/2$.

The seed supplies a scale factor $s$ and a phase $U$, with $\log_2 s$ and $U$ independent and uniform on $[0,1)$.

Given~$s$, choose the unique scale interval $[L,2L)$ containing~$V^*(R)$, where $L=\bar q s2^j$ for some $j\in\mathbb Z$. The left endpoint $L$ determines the grid spacing $2\Delta=8\sqrt{\bar q L}$. The phase~$U$ shifts this grid to the right by~$2\Delta U$. The nearest grid point to~$C$ has index~$\iota$, where
\begin{align}
C&=2\left(\sum_{i\in\mathcal B}w_i-\sum_{j\in\mathcal S}w_j\right),&
\Delta&=4\sqrt{\bar q L},\nonumber\\
\iota&=\left\lfloor C/(2\Delta)-U+1/2\right\rfloor,&
\Theta&=2\Delta(\iota+U),\qquad \delta=(C-\Theta)/2\,.
\label{eq:body-rounding}
\end{align}
Every value in $[\Theta-\Delta,\Theta+\Delta)$ rounds to~$\Theta$, so $|\delta|\le\Delta/2$. For a fixed scale interval, removing an order changes the center only if the random shift places a cell boundary between the old and new values of~$C$.

If restoring a buyer of weight~$\beta$ leaves the center unchanged, $C$ rises by~$2\beta$ and $\delta$ by exactly~$\beta$. Applying the same argument one order at a time gives the following lemma.
\begin{lemma}\label{lem:accepted}
Fix the capped capacity functions $a_c,c_c$, the scale interval $[L,2L)$, and the center~$\Theta$. Let $J$ and~$J'$ denote the scores before and after adding orders, each with $\delta=(C-\Theta)/2$ for its own imbalance~$C$. If every added order accepts $\pi=\min\argmax_{p\ge0}J(p)$, then $\min\argmax_{p\ge0}J'(p)=\pi$.
\end{lemma}

Algorithm~\ref{alg:pricing} returns the price and the data needed for certification.
\begin{algorithm}[!htbp]
\caption{Pricing}\label{alg:pricing}
\small
\begin{algorithmic}[1]
\Function{Pricing}{$R,\omega$}
  \State $v\gets\max_{p\ge0}F_R(p)$
  \State \textbf{if} $v\le64\bar q$ \textbf{then} \Return $(\rho,(v))$
  \State $j\gets\lfloor\log_2(v/(\bar q s))\rfloor,\quad L\gets\bar q s2^j,\quad\Delta\gets4\sqrt{\bar q L}$
  \State $w_k\gets2\xi_k\hat q_k\quad(k\in\mathcal B\cup\mathcal S)$
  \State $C\gets2(\sum_{i\in\mathcal B}w_i-\sum_{j\in\mathcal S}w_j)$
  \State $\iota\gets\lfloor C/(2\Delta)-U+1/2\rfloor,\quad\delta\gets C/2-\Delta(\iota+U)$
  \State \Return $(\min\argmax_{p\ge0}J(p),\,(v,C,L,\Delta,\iota))$ \Comment{\eqref{eq:body-score}}
\EndFunction
\end{algorithmic}
\end{algorithm}
\FloatBarrier

\subsection{Matching and Certification}\label{sec:trade-certificate}
At the selected price $\pi=\Sigma(R)$, a \emph{trade} $(e,q_e)$ transfers $q_e>0$ units from seller~$j$ to buyer~$i$ along the edge $e=(i,j)$. The pool may take either role. Write $E(e)$ for the users on~$e$, excluding the pool.

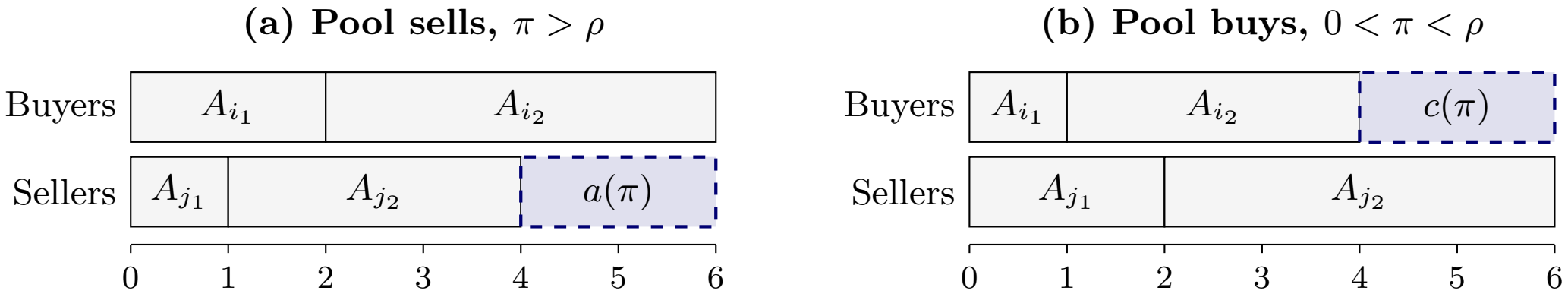
\begin{figure}[!htbp]
\centering
\begin{tikzpicture}[x=.85cm,y=.82cm,font=\small,
 user/.style={draw,fill=black!4},pool/.style={draw=paperlink,thick,dashed,fill=paperlink!12}]
\foreach \offset/\titletext in {0/{(a) Pool sells, $\pi>\rho$},8.6/{(b) Pool buys, $0<\pi<\rho$}}{
\begin{scope}[shift={(\offset,0)}]
\node[font=\small\bfseries] at (3,1.42) {\titletext};
\node[left] at (0,.55) {Buyers};
\node[left] at (0,-.35) {Sellers};
\foreach \t in {0,...,6}{
  \draw (\t,-.91)--(\t,-1.0) node[below,font=\footnotesize] {$\t$};
}
\draw (0,-.91)--(6,-.91);
\end{scope}}
\draw[user] (0,.18) rectangle (2,.92) node[midway] {$A_{i_1}$};
\draw[user] (2,.18) rectangle (6,.92) node[midway] {$A_{i_2}$};
\draw[user] (0,-.72) rectangle (1,.02) node[midway] {$A_{j_1}$};
\draw[user] (1,-.72) rectangle (4,.02) node[midway] {$A_{j_2}$};
\draw[pool] (4,-.72) rectangle (6,.02) node[midway] {$a(\pi)$};
\begin{scope}[shift={(8.6,0)}]
\draw[user] (0,.18) rectangle (1,.92) node[midway] {$A_{i_1}$};
\draw[user] (1,.18) rectangle (4,.92) node[midway] {$A_{i_2}$};
\draw[pool] (4,.18) rectangle (6,.92) node[midway] {$c(\pi)$};
\draw[user] (0,-.72) rectangle (2,.02) node[midway] {$A_{j_1}$};
\draw[user] (2,-.72) rectangle (6,.02) node[midway] {$A_{j_2}$};
\end{scope}
\end{tikzpicture}
\caption{The first four units match users directly. The pool (dashed) sells two units to $i_2$ in (a) and buys two from $j_2$ in (b).}\label{fig:priorities}
\end{figure}

\paragraph{Matching.}
List users accepting $\pi$ in priority orders $\sigma_B,\sigma_S$. Append the pool to each list, as a buyer of capacity $c(\pi)$ and a seller of capacity $a(\pi)$ (Figure~\ref{fig:priorities}). Call the resulting lists $B$ and $S$.

Lay each list out end to end. Entry $k$ has length $h_k=\hat q_k$ for a user, even if $w_k=0$, and the corresponding capacity for the pool. Writing $t\prec k$ for earlier entries on that list, define the \emph{priority interval}
\[
 \ell_k=\sum_{t\prec k}h_t,\qquad r_k=\ell_k+h_k,\qquad A_k=[\ell_k,r_k).
\]

For $e=(i,j)\in B\times S$ define $q_e=|A_i\cap A_j|$. The \emph{raw edges} and \emph{tentative trades} are
\[
 \mathcal E=\{e\in B\times S:q_e>0\},\qquad
 \mathcal T=\{(e,q_e):e\in\mathcal E\}.
\]
User~$k$'s \emph{raw allocation} is $x_k(\pi)=\sum_{e\in\mathcal E:\,k\in E(e)}q_e$. The two lists overlap first on $\min\{D(\pi),S(\pi)\}$ units of private matches. The pool then fills the excess up to its capacity. It follows immediately from~\eqref{eq:volume} and the zero-price case that $\sum_k x_k(\pi)=F_R(\pi)$.

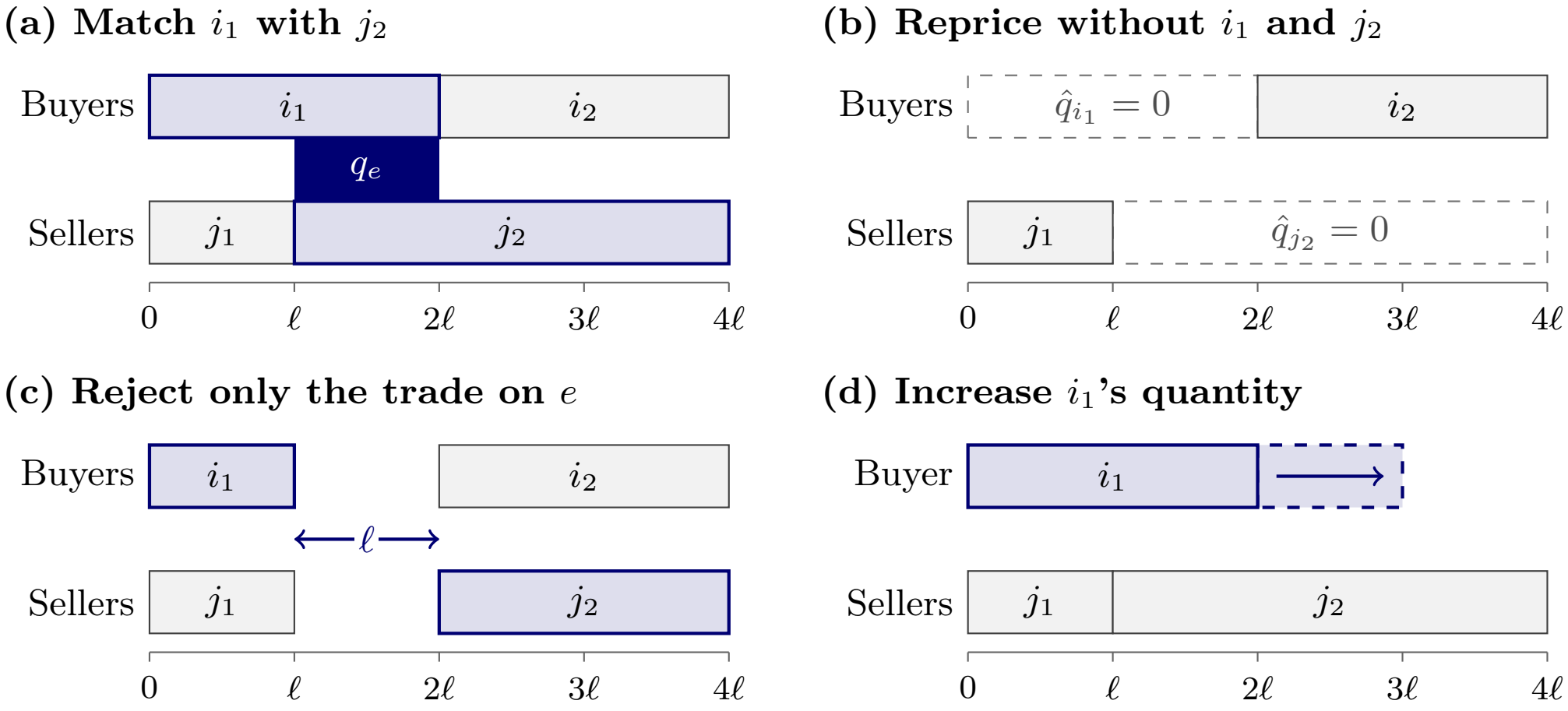
\begin{figure}[htbp]
\centering
\begin{tikzpicture}[x=1.23cm,y=1cm,font=\small,
  heading/.style={anchor=west,font=\small\bfseries,inner sep=0pt},
  order/.style={draw=black!75,fill=black!5},
  focus/.style={draw=paperlink,fill=paperlink!13,thick},
  omitted/.style={draw=black!55,dashed,text=black!70}]
\newcommand{\matchaxes}[2]{%
  \node[heading] at (-1.02,1.23) {#1};
  \node[left] at (0,.535) {#2};
  \node[left] at (0,-.535) {Sellers};
  \draw[black!60] (0,-.96)--(4,-.96);
  \foreach \t/\lab in {0/0,1/\ell,2/2\ell,3/3\ell,4/4\ell}
    \draw[black!60] (\t,-.96)--(\t,-1.04) node[below,text=black,font=\footnotesize] {$\lab$};}
\matchaxes{(a) Match $i_1$ with $j_2$}{Buyers}
\fill[paperlink] (1,-.27) rectangle (2,.27) node[midway,white] {$q_e$};
\draw[order] (2,.27) rectangle (4,.8) node[midway] {$i_2$};
\draw[order] (0,-.8) rectangle (1,-.27) node[midway] {$j_1$};
\draw[focus] (0,.27) rectangle (2,.8) node[midway] {$i_1$};
\draw[focus] (1,-.8) rectangle (4,-.27) node[midway] {$j_2$};
\begin{scope}[xshift=6.95cm]
\matchaxes{(b) Reprice without $i_1$ and $j_2$}{Buyers}
\draw[omitted] (0,.27) rectangle (2,.8) node[midway] {$\hat q_{i_1}=0$};
\draw[omitted] (1,-.8) rectangle (4,-.27) node[midway] {$\hat q_{j_2}=0$};
\draw[order] (2,.27) rectangle (4,.8) node[midway] {$i_2$};
\draw[order] (0,-.8) rectangle (1,-.27) node[midway] {$j_1$};
\end{scope}
\begin{scope}[yshift=-3.14cm]
\matchaxes{(c) Reject only the trade on $e$}{Buyers}
\draw[focus] (0,.27) rectangle (1,.8) node[midway] {$i_1$};
\draw[order] (2,.27) rectangle (4,.8) node[midway] {$i_2$};
\draw[order] (0,-.8) rectangle (1,-.27) node[midway] {$j_1$};
\draw[focus] (2,-.8) rectangle (4,-.27) node[midway] {$j_2$};
\draw[<->,paperlink,thick] (1,0)--(2,0) node[midway,fill=white,inner sep=1pt] {$\ell$};
\end{scope}
\begin{scope}[xshift=6.95cm,yshift=-3.14cm]
\matchaxes{(d) Increase $i_1$'s quantity}{Buyer}
\draw[focus,dashed] (2,.27) rectangle (3,.8);
\draw[->,thick,paperlink] (2.13,.535)--(2.87,.535);
\draw[focus] (0,.27) rectangle (2,.8) node[midway] {$i_1$};
\draw[order] (0,-.8) rectangle (1,-.27) node[midway] {$j_1$};
\draw[order] (1,-.8) rectangle (4,-.27) node[midway] {$j_2$};
\end{scope}
\end{tikzpicture}
\caption{Detail of a larger matching with $e=(i_1,j_2)$. The band in (a) joins $i_1$ and $j_2$ over $[\ell,2\ell)$, so $q_e=\ell>0$. Dashed boxes in (b) show the original spans of the two orders set to zero for repricing. Rejecting $e$ leaves a gap of length $\ell$ on each side (c). In a separate comparison (d), increasing $i_1$'s quantity from $2\ell$ to $3\ell$ at fixed price and priorities preserves both original overlaps.}\label{fig:interval-matching}
\end{figure}

\paragraph{External prices.}
A user may be able to obtain a better price by changing a limit or withholding quantity. Following Ha and Hartline~\cite{ha2013consensus}, we price each potential edge $e$ using only the other users' orders,
\[
 p_e=\Sigma(R_{-E(e)}).
\]
Neither party can change $p_e$. In Figure~\ref{fig:interval-matching}(a)--(b), $q_e=\ell$, but repricing removes the full $2\ell$ and $3\ell$ units of the two orders.

\paragraph{Certification.}
A buyer might still influence whether the batch clears at $p_e$. If withholding quantity earns the buyer a profitable trade, our rule preserves those units at the same price when the buyer reports the true quantity. Changing one accepting limit to another should also leave the offer intact. The same logic applies to sellers.

Start from $R_{-E(e)}$ and use subscript $e$ for quantities computed there. A \emph{restoration} $R'$ puts back each user $k\in E(e)$ with a limit accepting $p_e$ and a quantity $q'_k\in[\hat q_k,\bar q]$. We want $\Sigma(R')=p_e$ for every such $R'$.

Each restoration adds at most one order per side. Hence each bound in~\eqref{eq:volume} rises by at most $2\bar q$, and
\[
 V^*(R')\in[V_e^*,V_e^*+2\bar q].
\]
If this entire interval lies at or below $64\bar q$, every restoration selects the spot price $p_e=\rho$.

For $V_e^*>64\bar q$, Lemma~\ref{lem:accepted} preserves $p_e$ if the volume stays in $[L_e,2L_e)$ and the imbalance rounds to the same center $\Theta_e=2\Delta_e(\iota_e+U)$. The rounding cell is $[\Theta_e-\Delta_e,\Theta_e+\Delta_e)$.

For $e=(i,j)$ the restored imbalance is
\[
 C(R')=C_e+4\xi_i q'_i-4\xi_j q'_j,
\]
omitting the pool's term for a pool trade. Let $I_e$ be the smallest closed interval containing $C_e$ and all restored imbalances. It suffices to check its two endpoints.

\begin{figure}[htbp]
\centering
\begin{tikzpicture}[x=.92cm,y=.72cm,font=\small]
\draw[very thick] (0,2.3)--(10,2.3);
\fill (0,2.3) circle (2pt);
\draw[fill=white] (10,2.3) circle (2pt);
\node[above] at (0,2.3) {$\Theta_e-\Delta_e$};
\node[above] at (10,2.3) {$\Theta_e+\Delta_e$};
\node[above] at (5,2.3) {fixed rounding cell};
\draw[densely dotted] (4.4,-.3)--(4.4,2.05);
\node[below] at (4.4,-.3) {$C_e$};
\draw[line width=2pt,paperlink] (1.5,1.35)--(8.5,1.35);
\fill[paperlink] (1.5,1.35) circle (2pt);
\fill[paperlink] (8.5,1.35) circle (2pt);
\node[left] at (1.5,1.35) {$I_e$};
\draw[line width=2pt,paperlink] (3.2,.35)--(7,.35);
\fill[paperlink] (3.2,.35) circle (2pt);
\fill[paperlink] (7,.35) circle (2pt);
\node[left] at (2.95,.24) {$I'_e$};
\draw[->] (1.5,1.08)--(3.1,.58);
\draw[->] (8.5,1.08)--(7.1,.58);
\end{tikzpicture}
\caption{The cell test in~\eqref{eq:body-certificate} (schematic). Increasing either quantity report cannot enlarge~$I_e$. Here both users raise their reports, and $I'_e\subseteq I_e\subseteq[\Theta_e-\Delta_e,\Theta_e+\Delta_e)$.}\label{fig:certificate}
\end{figure}
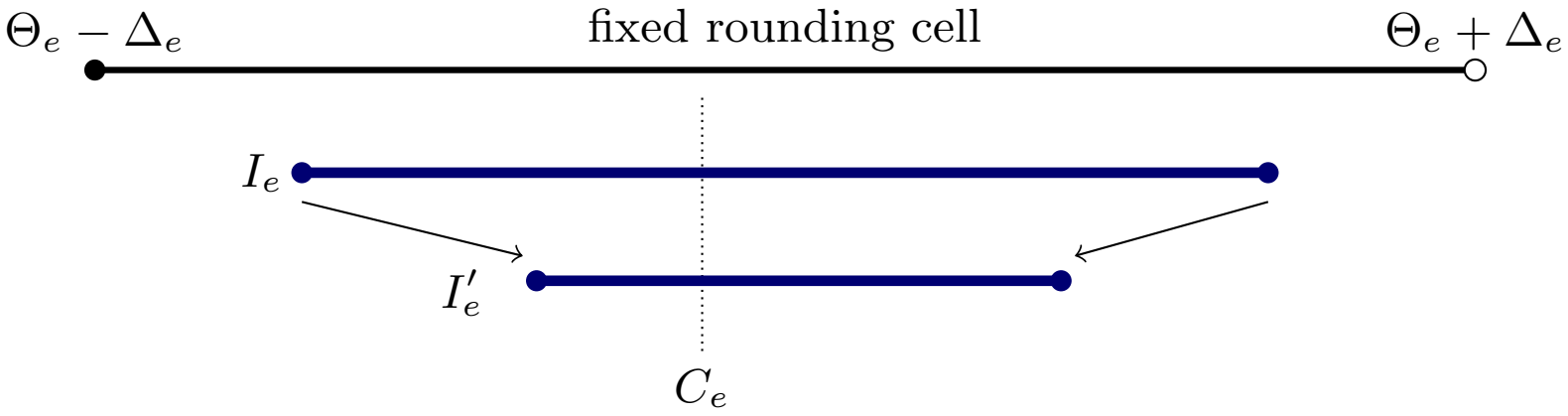

The external price must also allow the proposed direction of trade. Define
\[
 \Pi_e=
 \begin{cases}
 (\rho,\infty) & \text{if the pool sells},\\
 \left[0,\rho\right) & \text{if the pool buys},\\
 \left[0,\infty\right) & \text{for a private match}.
 \end{cases}
\]
Combining the direction and interval tests gives
\begin{equation}\label{eq:body-certificate}
 \operatorname{Cert}(e)\iff p_e\in\Pi_e\ \land\
 \begin{cases}
 V_e^*+2\bar q\le64\bar q & V_e^*\le64\bar q,\\[2pt]
 \begin{aligned}
 &[V_e^*,V_e^*+2\bar q]\subseteq[L_e,2L_e)\\
 &{}\land I_e\subseteq[\Theta_e-\Delta_e,\Theta_e+\Delta_e)
 \end{aligned} & V_e^*>64\bar q.
 \end{cases}
\end{equation}
Raising a reported quantity narrows the set of restorations while leaving the price calculation on $R_{-E(e)}$ unchanged (Figure~\ref{fig:certificate}).
\begin{lemma}\label{lem:certificate}
If $\operatorname{Cert}(e)$ holds, then $\Sigma(R')=p_e$ for every restoration $R'$. Increasing any $\hat q_k$ with $k\in E(e)$ preserves $\operatorname{Cert}(e)$.
\end{lemma}

Appendix~\ref{app:certification} gives the endpoints of $I_e$ and proves Lemma~\ref{lem:certificate}.

\paragraph{Execution.}
\textsc{Execute} sums the quantities of certified trades with $p_e=\pi$ for each user. Thus
\[
 \mathcal T'=\{(e,q_e)\in\mathcal T:\operatorname{Cert}(e)\land p_e=\pi\},
 \qquad z_k=\sum_{(e,q_e)\in\mathcal T':\,k\in E(e)}q_e.
\]
We never rematch rejected units. A rejected private match leaves equal gaps on both sides (Figure~\ref{fig:interval-matching}(c)), preserving $d$. A rejected pool trade moves $d$ toward zero.

Algorithm~\ref{alg:trades} advances past the interval ending first, or both on a tie. For each trade it queries $p_e$ and the test data $\mathcal D_e$. Section~\ref{sec:algorithm} shows how to reuse market data to compute all these external prices in near-linear time.
\begin{algorithm}[!htbp]
\caption{Matching and certification}\label{alg:trades}
\small
\begin{algorithmic}[1]
\Function{Matching}{$R,\pi,\omega$}
  \State $(B,S)\gets\Call{PriorityIntervals}{R,\pi,\sigma_B,\sigma_S}$
  \State $u\gets1,\quad v\gets1,\quad\mathcal T\gets\varnothing$
  \While{$u\le |B|\land v\le |S|$}
    \State $i\gets B[u],\quad j\gets S[v]$
    \State $[\ell_i,r_i)\gets A_i,\quad [\ell_j,r_j)\gets A_j$
    \State $q\gets\min\{r_i,r_j\}-\max\{\ell_i,\ell_j\}$
    \If{$q>0$}
      \State $\mathcal T\gets\mathcal T\cup\{((i,j),q)\}$
    \EndIf
    \State \textbf{if} $r_i\le r_j$ \textbf{then} $u\gets u+1$
    \State \textbf{if} $r_j\le r_i$ \textbf{then} $v\gets v+1$
  \EndWhile
  \State \Return $\mathcal T$
\EndFunction
\Function{Certification}{$R,\pi,\mathcal T,\omega$}
  \State $\mathcal T'\gets\varnothing$
  \For{$(e,q_e)\in\mathcal T$}
    \State $(p_e,\mathcal D_e)\gets\Call{Pricing}{R_{-E(e)},\omega}$
    \If{$\operatorname{Cert}(e)\land p_e=\pi$} \Comment{\eqref{eq:body-certificate} with $\mathcal D_e$}
      \State $\mathcal T'\gets\mathcal T'\cup\{(e,q_e)\}$
    \EndIf
  \EndFor
  \State \Return $\mathcal T'$
\EndFunction
\end{algorithmic}
\end{algorithm}
\FloatBarrier

\subsection{Pricing from One Side}\label{sec:thin-rule}
When one side has at most one user, the larger side alone can trade at least $V^*-2\bar q$ with the pool. In a nonempty batch we therefore use the larger side to set the price, choosing buyers in a tie. We illustrate the rule with buyer pricing and $x_0>\bar q$. Appendix~\ref{app:thin} gives the seller pricing rule, handles small reserves and empty batches, and proves the incentive and volume guarantees for one-sided pricing.

\paragraph{Prices and capacities.}
Using the random shift $\phi$ from Algorithm~\ref{alg:mechanism}, we construct a grid of pool capacities. The pool can sell $g_j$ units at price $p_j$, where
\[
 g_j=\frac{\bar q}{4}(j+\phi)^2<x_0,\qquad p_j=\frac{y_0}{x_0-g_j},\qquad j=1,\ldots,J,
\]
and $J$ is the last index with $g_j<x_0$.

\paragraph{Price selection.}
Let $D_{-i}$ denote demand without buyer $i$. Test whether this demand at the next price covers the current capacity. Write $j_i$ for the first failure, taking next-price demand to be zero at $J$.
\[
 j_i=\min\{j:D_{-i}(p_{j+1})<g_j\},\qquad
 j_*=\min_i j_i,\qquad \pi=p_{j_*}.
\]

\paragraph{Allocation.}
At $\pi$, give accepting buyers provisional allocations $x_i$ in fixed priority order up to $g_{j_*}$ in total. Keep only those whose first failure occurs at $j_*$, without reallocating the rest.
\[
 z_i=x_i\ind\{j_i=j_*\},\qquad Q_S=\min\{S(\pi),\textstyle\sum_i z_i\}.
\]
Each trading buyer pays $p_{j_i}$ per unit, a price fixed by the other buyers. The pool supplies $Q_B-Q_S$.

\paragraph{Filtering loss.}
A single deletion reduces demand by at most $\bar q$. Thus
\[
 z_i<x_i\quad\Longrightarrow\quad g_{j_*}\le D(p_{j_*+1})<g_{j_*}+\bar q.
\]
Below this range all tests fail at $j_*$. At or above its upper endpoint none can fail.

\section{Analysis}\label{sec:guarantees}
We first establish the economic guarantees of Algorithm~\ref{alg:mechanism} for every seed. To measure their cost, we then compare expected volume with $V^*$ on the same orders.
\subsection{Economic Properties}\label{sec:cert-to-wqic}
The following theorem shows that our mechanism satisfies the desired economic properties.
\begin{theorem}[Economic properties]\label{thm:economic}
For every seed $\omega$, Algorithm~\ref{alg:mechanism} clears at a uniform price, is feasible, and satisfies ex post IR and WQIC.
\end{theorem}
We outline the proof for the bilateral rule, starting with what certification preserves in a single batch. Removing a private match leaves net trade with the pool unchanged. Removing a pool trade moves net trade toward zero. Thus the retained trades remain feasible at the original price $\pi$, which all participants accept. A truthful user trades at most the target quantity, so acceptance of $\pi$ gives ex post IR.

For WQIC, we first vary one user's limit at a fixed quantity. We then vary that user's quantity at the truthful limit.

\paragraph{Changing the limit price.}
Fix the seed and all reports except $k$'s. When $k$ reports limit $v$ and quantity $h$, write $\pi(v,h)$ for the clearing price and $z_k(v,h)$ for $k$'s final allocation. A buyer accepts $p_h$ by bidding at least $p_h$, a seller by asking at most $p_h$.
\begin{lemma}[A single offer]\label{lem:one-offer}
Under the bilateral rule of Algorithm~\ref{alg:mechanism}, for each $h$ there exist $p_h\ge0$ and $Z_h\in[0,h]$ such that for every limit $v$,
\[
 z_k(v,h)=
 \begin{cases}
 Z_h\ind\{v\ge p_h\}, & k\in\mathcal B,\\
 Z_h\ind\{v\le p_h\}, & k\in\mathcal S,
 \end{cases}
 \qquad z_k(v,h)>0\ \Longrightarrow\ \pi(v,h)=p_h.
\]
\end{lemma}
A user may trade with several counterparties, yet at any fixed quantity the entire batch presents that user with a single offer. For instance, a buyer who can obtain $Z_h$ units at $p_h$ cannot secure a discount by lowering the bid or obtain more by raising it. Any bid below $p_h$ gives up all $Z_h$ units.

This explains the zero in~\eqref{eq:unit}. A user who has overstated quantity may prefer to forgo a trade that would incur a loss. Changing the limit can then secure zero utility, but it cannot turn the loss into a profit. If the true limit rejects the offer, accepting it cannot yield positive utility either.

\paragraph{Withholding quantity.}
The offer in Lemma~\ref{lem:one-offer} may still vary with $h$. To test whether withholding pays, we keep the limit truthful and track the allocation as $k$ raises $h$ to the true target $q$.
\begin{lemma}[Preservation of allocated units]\label{lem:preserve-fill}
Under the bilateral rule, for each limit $v$ and all legal $h'\ge h$,
\[
 z_k(v,h)>0\ \Longrightarrow\ \pi(v,h')=\pi(v,h)\quad\text{and}\quad z_k(v,h')\ge z_k(v,h).
\]
\end{lemma}
A buyer who withholds demand might hope to pay less on the units still purchased. Lemma~\ref{lem:preserve-fill} rules out precisely that saving. Whenever the smaller order trades, reporting the true quantity buys at least as many units at the same price. The extra units have nonnegative surplus at the truthful bid. The same argument applies to a seller who withholds supply.

If withholding leaves the user with no trade, IR already makes truth telling at least as good. This gives the quantity condition of WQIC. Appendix~\ref{app:validity} proves both lemmas.
\Needspace{14\baselineskip}
\subsection{Expected Trading Volume}\label{sec:sqrt-loss}
The incentive argument relies on discarding trades that fail certification. If many trades fail, little may remain even at a price that supports a large volume. The next theorem bounds the combined loss from price selection and certification.
\begin{theorem}[Volume guarantee]\label{thm:upper}
For every fixed profile $R$, Algorithm~\ref{alg:mechanism} satisfies
\begin{equation}\label{eq:upper}
\E_\omega V\ge\max\{0,\optvol{}-c_*\sqrt{\qmax{}\optvol{}}-15\qmax{}\},\qquad
c_*=4c_0+2+8\sqrt2<19\,,
\end{equation}
where $c_0=\int_0^\infty e^{-t^2/2}\,dt$.
\end{theorem}
Dividing the loss bound by $V^*$ shows that the expected fraction lost vanishes as $V^*/\bar q$ grows, uniformly over $\gamma$, reserves, and seller penalties. With the stated constants, the guarantee becomes positive just above $V^*/\bar q=365$. We return to smaller markets in Section~\ref{sec:smaller-markets}.

We outline the proof for the bilateral rule when $V^*>68\bar q$. For $V^*\le68\bar q$, nonnegative volume suffices for~\eqref{eq:upper}. Matching allocates $F_R(\pi)$ units before certification, so for every seed
\[
 V^*-V=\underbrace{V^*-F_R(\pi)}_{\text{price selection}}
       +\underbrace{F_R(\pi)-V}_{\text{certification}}\,.
\]
Recall that Section~\ref{sec:core-selector} rounds the imbalance $C$ to the nearest point $\Theta$ on a grid with spacing $2\Delta$. A finer grid reduces the rounding error in the score. A coarser grid makes it more likely that the center stays fixed when certification removes the orders involved in a trade.

We first compare the scores at an optimal price and at $\pi$ to bound the loss from price selection. For certification, we show that away from the boundaries of the rounding cell and scale interval, each rejected trade involves a user whose removal alone changes the price. We can then bound the certification loss by summing those users' raw allocations and counting both sides of each match.

\paragraph{Price selection.}
Fix a price $p_*$ maximizing $F_R$ before drawing the weights. Since $J(\pi)\ge J(p_*)$,
\[
 V^*-F_R(\pi)\le \bigl[F_R(p_*)-J(p_*)\bigr]_+
                    +\bigl[J(\pi)-F_R(\pi)\bigr]_+ .
\]
The first term measures how much the score underestimates volume at $p_*$. Consider the part due to sampling demand. Write $D=D(p_*)$ and $D_w=D_w(p_*)$. An optimal allocation uses at most $\min\{D,V^*\}$ units on the buyer side, so only a drop below this level can hurt. Since $D_w-D$ is symmetric with variance at most $\bar q D$, the expected demand deficit satisfies
\[
 \E\bigl[(\min\{D,V^*\}-D_w)_+\bigr]\le \tfrac12\sqrt{\bar q V^*}.
\]
For $D>V^*$, the deficit is at most $V^*/D$ times $(D-D_w)_+$. The same argument applies to supply.

The second term measures overestimation at $\pi$. If two prices support similar volumes, an upward fluctuation in one score can tip the choice toward that price. A bound for a price fixed in advance misses this effect. We therefore bound overestimation at all prices simultaneously. Rank buyers by decreasing bid and sellers by increasing ask. The orders accepting any price form a prefix on each side. For the first $k$ orders on either side, write
\[
 H_k=\sum_{i=1}^k\hat q_i,\qquad
 Z_k=\sum_{i=1}^k(2\xi_i-1)\hat q_i
     =\sum_{i=1}^k w_i-H_k .
\]
Halving a feasible weighted allocation makes it feasible on the original orders. Hence weighted volume never exceeds $2V^*$, and we can truncate both sides' totals at $2V^*$ without changing that volume. It suffices to bound the maximum of $(Z_k)_+$ over prefixes with $H_k\le2V^*$. Its expectation is $O(\sqrt{\bar q V^*})$, as for the demand and supply deficits at $p_*$.
\begin{lemma}[Loss from price selection]\label{lem:selection-loss}
For the bilateral rule with $V^*>68\bar q$,
\[
 V^*-\E F_R(\pi)
 \le (2+4\sqrt2)\sqrt{\bar q V^*}+\bar q+\E[\Delta/2].
\]
\end{lemma}
The first term covers both sampling errors, and $\bar q$ covers the cap on pool sales. Only the last term depends on the grid. The adjustment $\delta$ can change the comparison between $\pi$ and $p_*$ by at most $2|\delta|$, whose mean over the random shift is $\Delta/2$.

\paragraph{Certification.}
To compute the external price of a pool trade we remove one user's order. For a match between buyer $i$ and seller $j$, we remove both orders. Even if neither order alone changes the price, removing them together might appear to do so. The next lemma rules this out away from the boundaries of the scale interval and the rounding cell.
\Needspace{7\baselineskip}
\begin{lemma}[Removing both orders]\label{lem:joint-body}
For the bilateral rule with $V^*>68\bar q$, suppose $[V^*-2\bar q,V^*+2\bar q]\subseteq[L,2L)$ and $|C-\Theta|+4\bar q<\Delta$. For every tentative private match $(i,j)$,
\[
 \Sigma(R_{-\{i\}})=\Sigma(R_{-\{j\}})=\pi
 \quad\Longrightarrow\quad \Sigma(R_{-\{i,j\}})=\pi .
\]
\end{lemma}
The first condition keeps the scale interval fixed when we remove the orders involved in a trade or restore them as in Section~\ref{sec:trade-certificate}. Indeed, the entire range $[V_e^*,V_e^*+2\bar q]$ lies within $2\bar q$ of $V^*$. Likewise, every imbalance in $I_e$ lies within $4\bar q$ of $C$, so the second condition keeps the rounding center at $\Theta$.

Thus a trade with $p_e=\pi$ survives certification. By the lemma, every rejected trade must involve a user whose removal alone changes the price. Rejecting a private match costs twice the quantity that user loses on the match, while rejecting a pool trade costs just that quantity. Hence
\[
 F_R(\pi)-V\le 2\sum_{i:\,\Sigma(R_{-\{i\}})\ne\pi} x_i(\pi).
\]
Even if a buyer trades with many sellers, we now need only one price comparison for that buyer.

To estimate the sum, fix the scale interval $[L,2L)$ and hence the grid spacing $2\Delta$. For $a\in\{0,1\}$, let $\Theta_i^a$ and $\pi_i^a$ be the center and price with $\xi_i=a$. Setting $\xi_i=0$ removes order $i$ from pricing. To isolate the effect of the price change on $i$'s raw allocation $x_i^a=x_i(\pi_i^a)$, we keep $i$'s quantity and priority in matching the same at both prices.

When $\Theta_i^0=\Theta_i^1$, Lemma~\ref{lem:accepted} lets us express the effect of a price change in terms of allocations. Holding all randomness except $\xi_i$ fixed, we have
\[
 \E_{\xi_i}\!\left[x_i(\pi)\ind\{\pi\ne\pi_i^0\}\right]=\frac{x_i^1-x_i^0}{2}=\E_{\xi_i}\!\left[(2\xi_i-1)x_i(\pi)\right].
\]
The left side measures the raw allocation at risk when order $i$ is removed. On the right, summing over users brings back the signs in $Z_k$. For an accepting prefix of size $H_k>0$ allocated $B$ units, random priority puts the expected signed allocation within $2\bar q$ of $(B/H_k)Z_k$. Thus even a very long prefix matters only in proportion to the fraction allocated, up to this error.

If $\Theta_i^0\ne\Theta_i^1$, the left side can exceed the right by at most $x_i^0/2=\E_{\xi_i}[\xi_i x_i^0]$. This lets us count only users with $\xi_i=1$. Switching off a buyer's weight decreases $C$ by at most $4\bar q<2\Delta$, so every change of center leads to $\Theta-2\Delta$. For $x_i^0>0$, Lemma~\ref{lem:accepted} preserves the price when we restore that weight at this center. Thus all such buyers receive their $x_i^0$ at one common price on the full profile, and the sum is at most $V^*$.

For sellers the common center is $\Theta+2\Delta$. A change on either side requires $C$ to lie within $4\bar q$ of a cell boundary. Given $L$ and the bits, the random shift puts $C$ this close to a boundary with probability at most $4\bar q/\Delta$.
\begin{lemma}[Loss from certification]\label{lem:cert-loss}
For the bilateral rule with $V^*>68\bar q$,
\[
 \E[F_R(\pi)-V]\le 4c_0\sqrt{\bar q V^*}+14\bar q
       +\E[12\bar q V^*/\Delta].
\]
\end{lemma}
If $C$ lies within $4\bar q$ of a cell boundary, we can bound the entire certification loss by $V^*$. This contributes at most $\E[4\bar q V^*/\Delta]$ to the last term. A scale boundary lies within $2\bar q$ of $V^*$ with probability $O(\bar q/V^*)$, so even losing all volume in that case costs only $O(\bar q)$ in expectation.

\paragraph{Choosing the grid spacing.}
Adding Lemmas~\ref{lem:selection-loss} and~\ref{lem:cert-loss} leaves just two terms that depend on the grid,
\[
 \E\left[\underbrace{\Delta/2}_{\text{price selection}}
        +\underbrace{12\bar q V^*/\Delta}_{\text{certification}}\right].
\]
The choice $\Delta=4\sqrt{\bar q L}$ with $L\le V^*<2L$ makes both terms of order $\sqrt{\bar q V^*}$. Their sum is at most $4\sqrt{2\bar q V^*}$, giving~\eqref{eq:upper}. Appendix~\ref{app:upper} proves the three lemmas and verifies the constants.

\Needspace{9\baselineskip}
\begin{remark}[Volume relative to the true optimum]\label{sec:scope}
Suppose every user reports the true limit price and a quantity $\hat q_k\ge q_k$. Every allocation feasible at the true types $\mathbf t$ remains feasible under the reports $\hat{\mathbf t}$, so $V^*(\hat{\mathbf t})\ge V^*(\mathbf t)$. Proposition~\ref{prop:true-volume} then gives the same guarantee relative to the true optimum,
\[
 \E_\omega V_M(\hat{\mathbf t},\omega)
 \ge \bigl[V^*(\mathbf t)-c_*\sqrt{\bar q V^*(\mathbf t)}-15\bar q\bigr]_+\,.
\]
\end{remark}

\Needspace{11\baselineskip}
\section{A Lower Bound on Volume Loss}\label{sec:lower}
The square-root loss in Theorem~\ref{thm:upper} arises from a particular way of choosing and certifying a price. We now show that every feasible uniform-price mechanism satisfying IR and WQIC on the full domain must incur a loss of this order on some markets. The obstruction comes from how a single buyer's demand can affect the price paid by everyone.

\subsection{Two Implications of WQIC for Buyers}
In Section~\ref{sec:cert-to-wqic} we used a single offer at each quantity to establish WQIC. We now ask when WQIC itself forces a mechanism to make a single offer and how the price of that offer can vary with the reported quantity.
\begin{lemma}[A single offer above the minimum quantity]\label{lem:menu}
Consider any feasible uniform-price mechanism satisfying ex post IR and WQIC on the full domain. Fix a buyer, the public parameters, the seed, and all other reports. For any quantity report $h\in[\qmin,\qmax]$, write $z(v),t(v)$ for the buyer's allocation and payment at bid $v$. If $z(v_0)>\qmin{}$ for some $v_0>0$, there exist $Z\in(\qmin{},h]$ and $p_c\ge0$ such that for every $v\ge0$,
\[
 (z(v),t(v))\in
 \begin{cases}
 \{(0,0)\} & v<p_c,\\
 \{(Z,p_c Z)\} & v>p_c,\\
 \{(0,0),(Z,p_c Z)\} & v=p_c>0,\\
 \left[0,Z\right]\times\{0\} & v=p_c=0.
 \end{cases}
\]
\end{lemma}
Ordinary single-parameter IC allows a buyer to obtain successively larger allocations at higher bids. Lemma~\ref{lem:menu} rules out this entire range of choices as soon as one positive bid secures more than $\underline q$ units. Every bid strictly above $p_c$ then buys exactly $Z$ units at $p_c$. Even a smaller, cheaper trade below the threshold is impossible. The reason is that WQIC also protects buyers whose true target is below the quantity they report. For such a buyer the extra units in a larger allocation may be worthless.
\Needspace{7\baselineskip}
The offer can still depend on the reported quantity. A buyer might be willing to pay a higher price per unit in exchange for a larger allocation. The next lemma shows why the mechanism cannot always make that tradeoff.
\begin{lemma}[The effect of increasing demand on price]\label{lem:direction}
Consider any feasible uniform-price mechanism satisfying ex post IR and WQIC on the full domain. Fix a buyer, the public parameters, the seed, and all other reports. At any fixed bid $b\ge0$, let $(Z,p)$ and $(Z',p')$ be the buyer's allocation and the clearing price for quantity reports $h,h'\in[\qmin,\qmax]$, respectively. Then
\[
 h'\ge h,\quad Z>\qmin{},\quad b>p\quad\Longrightarrow\quad p'\le p.
\]
\end{lemma}
The restriction is on the price itself. Even an increase in allocation large enough to compensate this buyer for a higher price would leave buyers with values between the two prices an incentive to withhold demand. Since the price is uniform, the implication extends to the whole market. If $b>p$, increasing this buyer's demand can raise the clearing price only if the buyer previously received at most $\underline q$ units. Appendix~\ref{app:buyer-menus} proves both lemmas.

\subsection{A Sequence of Markets with Increasing Demand}
For an integer $m\ge1$, consider a sequence of markets $R_0,R_1,\ldots,R_{4m}$. From $R_k$ to $R_{k+1}$, one buyer increases the requested quantity from $\bar q/2$ to $\bar q$. All other data stay fixed. At the low price $3/2$, the pool already sells as much as it can, so the extra demand adds no volume. At the higher price $2$, more sellers trade and the pool can supply the additional units.

At the start, keeping the low-value buyers in the market makes $3/2$ optimal. By the end, serving the extra demand makes $2$ optimal. Any price at least $2$ sacrifices volume at the start, and any price below $2$ does so at the end. To keep expected loss small throughout, a mechanism must therefore cross from below $2$ to at least $2$ with substantial probability. Yet Lemma~\ref{lem:direction} leaves few buyers able to cause this crossing if most demand is already met.

Let $n=64m^2$. The $n$ high-value buyers start with quantity $h=\bar q/2$. At step $k$, exactly $k$ of them have increased their quantity to $\bar q$. Table~\ref{tab:lower-family} describes $R_k$. Set $\underline q=\bar q/4$ and all seller penalties to $2$. The pool has reserves $(3A/2,3A/4)$, where $A=(n/4+2m)\bar q$.

\begin{table}[htbp]
\centering\small
\begin{tabular}{@{}llll@{}}
\toprule
Group & Unit value/cost & Quantity composition & Total quantity\\
\midrule
High buyers & $3$ & $k$ of $\bar q$, $n-k$ of $h$ & $(n/2+k/2)\bar q$\\
Low buyers & $3/2$ & one $\bar q$, $4m-2$ of $h$ & $2m\bar q$\\
Low sellers & $1$ & one $\bar q$, $n/2-2$ of $h$ & $n\bar q/4$\\
High sellers & $2$ & one $\bar q$, $2m-2$ of $h$ & $m\bar q$\\
\bottomrule
\end{tabular}
\caption{The lower-bound family. Only the high buyers' quantities change along the path.}\label{tab:lower-family}
\end{table}
\FloatBarrier

Moving from $3/2$ to $2$ loses $2m\bar q$ units of low-value demand but adds $m\bar q$ units of high-cost supply. It also allows the extra $k\bar q/2$ units of high-value demand to trade. No other price does better than both, so
\[
 V_k^*=\frac{3n}{4}\bar q+\bar q\max\Big\{\underbrace{2m}_{p=3/2},\,\underbrace{m+k/2}_{p=2}\Big\}.
\]
The two volumes coincide at $k=2m$. At the start, any price at least~$2$ loses at least~$m\bar q$. At the end, any price below~$2$ loses at least as much.

\paragraph{The probability of crossing the threshold.}
Choose the order of the $n$ high buyers uniformly at random, independently of the mechanism's seed. Increase demand for the first $4m$ buyers in that order, using the same seed along the path. Write $\pi_k,V_k$ for the price and volume on $R_k$. If every fixed profile lost less than $m\bar q/4$ in expectation, the endpoint losses would imply
\[
 \Prb(\pi_0<2)>\tfrac34,\qquad \Prb(\pi_{4m}<2)<\tfrac14,
 \qquad\text{so}\qquad
 \Prb(\exists\,k:\pi_k<2\le\pi_{k+1})>\tfrac12 .
\]
Yet when $\pi_k<2$, every high buyer bids $3>\pi_k$. By Lemma~\ref{lem:direction}, the next buyer can cause a crossing only if that buyer received at most $\underline q=\bar q/4$ of the requested $\bar q/2$ units. Each such buyer therefore accounts for at least $\bar q/4$ units of unfilled demand.

Below $2$ the high sellers do not trade, so the total quantity that could trade on the two sides is at most $(3n/4+2m+k/2)\bar q$. Thus unmet high demand is at most $V_k^*-V_k+k\bar q/2$. The next buyer is uniform among $n-k$ candidates. Dividing the bound on unmet demand by $\bar q/4$ bounds the number of candidates who could cause a crossing. Summing the resulting probability bounds gives
\[
 \Prb(\exists\,k:\pi_k<2\le\pi_{k+1})
 \le\sum_{k=0}^{4m-1}\frac{4\E[V_k^*-V_k]/\bar q+2k}{n-k}
 <\sum_{k=0}^{4m-1}\frac{m+2k}{64m^2-k}<\frac13\,.
\]
The two probability bounds are incompatible. If expected loss were small throughout, only $O(m)$ of the $\Theta(m^2)$ buyers could raise a price below $2$ at each step in expectation. Even with $4m$ opportunities this would leave too little chance of a crossing. Some fixed market must therefore lose at least $m\bar q/4$ in expectation over the seed, while $V^*=\Theta(m^2\bar q)$.

\begin{samepage}
\begin{theorem}[Volume loss]\label{thm:lower}
Fix any measurable, feasible uniform-price mechanism satisfying IR and WQIC on the full domain. For every $\bar q>0$ and integer $m\ge1$, set $n=64m^2$. Some instance from Table~\ref{tab:lower-family}, fixed before the seed is drawn, satisfies
\begin{align}
(3n/4+2m)\qmax{}&\le \optvol{}\le(3n/4+3m)\qmax{},\nonumber\\
\optvol{}-\vpriv&\ge\frac{16}{51}\optvol{},\qquad
\optvol{}-\E V\ge\frac{m\qmax{}}{4}\ge\frac{\sqrt{\qmax{}\optvol{}}}{4\sqrt{51}}\,.
\label{eq:lower}
\end{align}
\end{theorem}
\end{samepage}

Here $\underline q=\bar q/4$ and $\lambda_j=2$ for every seller. Quantities vary on both sides, and every compatible private pair has unit surplus at least $1/2$. Thus the loss persists even with $\gamma=4$ and a gain of at least $16V^*/51$ from pool access. Appendix~\ref{app:lower-family} verifies the price comparisons and Appendix~\ref{app:crossing-proof} gives the crossing argument.

The same square-root order also follows from buyer quantity-withholding protection alone, with a strictly positive private-surplus gap that may shrink with market size (Proposition~\ref{prop:quantity-only-lower}). The main lower bound keeps a fixed positive gap.

\subsection{Volume Guarantees in Smaller Markets}\label{sec:smaller-markets}
Fix $\gamma=\bar q/\underline q$. Table~\ref{tab:thickness} gives bounds on $\E_\omega V/V^*$ that hold for every profile of a given thickness. We require feasibility, uniform pricing, IR, and WQIC.

\begin{table}[!htbp]
\centering
\begin{tabular*}{.93\linewidth}{@{\extracolsep{\fill}}lccc@{}}
\toprule
Thickness $\tau=V^*/\bar q$ & $0<\tau<2/\gamma$ & $2/\gamma\le\tau\le2$ & $\tau>2$\\
\midrule
Guaranteed fraction $\E V/V^*$ & $\displaystyle\frac{\min\{\gamma\tau,1\}^2}{4\gamma\tau}$ & $0$ & $\displaystyle\frac{1}{12\gamma\tau}$\\[.4em]
\bottomrule
\end{tabular*}
\caption{Different mechanisms attain the two positive lower bounds. In the middle range, no mechanism guarantees a positive fraction.}\label{tab:thickness}
\end{table}
\FloatBarrier
Appendix~\ref{app:small-volume} proves these bounds and gives a single mechanism with a positive guarantee for every $\tau>2$ that also satisfies~\eqref{eq:upper} for $\tau\ge802$.

\section{Efficient Computation}\label{sec:algorithm}
We show how to clear a batch in $O(N\log N)$ time and $O(N)$ space in the ordered-field model. The difficulty is certification. A single match can admit infinitely many restorations. The interval tests in Section~\ref{sec:trade-certificate} require just one pricing query per trade. We preprocess the order book once and use binary search and segment trees to answer each query in $O(\log N)$ time.

\subsection{Maximizing the Score on a Price Interval}
\paragraph{Discretizing prices.}
Sort the distinct limit prices together with $0$, the spot price $\rho$, and the two prices at which the pool capacity caps bind. This gives a grid
\[
 0=p_0<p_1<\cdots<p_{M-1},\qquad M\le N+4 .
\]
Between grid points, accepting orders are fixed and at most one capacity varies, so the score is monotone. Beyond the grid it is constant. Since orders accept at their limits, some grid point maximizes the score.
\Needspace{7\baselineskip}
Write $D_k=D_w(p_k)$, $S_k=S_w(p_k)$, $a_k=a_c(p_k)$ and $c_k=c_c(p_k)$. A single sweep gives the three bounds in~\eqref{eq:body-score} before the adjustment,
\begin{equation}\label{eq:arrays}
 A_k=D_k+S_k,\qquad B_k=2D_k+c_k,\qquad C_k=2S_k+a_k .
\end{equation}

\paragraph{The query.}
The adjustment $\delta$ is common to all prices. To reuse these arrays after deleting orders, we will query different intervals with different parameters. Given $I=[u,v]$ and $\eta\in\mathbb R$, \textsc{RangeMax} finds
\[
 \max_{u\le k\le v}g_k(\eta),\qquad
 g_k(\eta)=\min\{A_k,B_k-\eta,C_k+\eta\},
\]
together with the smallest maximizing index. For the original batch, $g_k(\delta)=J(p_k)$.

\paragraph{Finding the three ranges.}
As $k$ increases, $D_k,c_k,B_k$ are nonincreasing and $S_k,a_k,C_k$ are nondecreasing. Although $A_k$ can move either way, the three terms still attain the minimum in a predictable order. Define
\[
 \ell_k=A_k-C_k=D_k-S_k-a_k,\qquad
 r_k=B_k-A_k=D_k-S_k+c_k .
\]
Both thresholds are nonincreasing, with $r_k-\ell_k=a_k+c_k\ge0$. Comparing each term with $A_k$ gives
\[
 g_k(\eta)=
 \begin{cases}
 C_k+\eta & \eta<\ell_k,\\
 A_k & \ell_k\le\eta\le r_k,\\
 B_k-\eta & \eta>r_k .
 \end{cases}
\]
For fixed $\eta$, binary search finds these three consecutive ranges. The score is nondecreasing on the left and nonincreasing on the right. Only the middle needs a segment tree, storing maxima of $(A_k,-k)$ to favor lower indices in ties. The query takes $O(\log N)$ time.

\subsection{Pricing after Removing Orders}\label{sec:exact-prices}
In a tentative match $(i,j)$, both users accept $\pi$, so $\hat s_j\le\pi\le\hat b_i$. Removing them subtracts constant amounts $\alpha,\beta$ from $D_k,S_k$ on each of at most three ranges.
\begin{center}
\begin{tabular}{@{}lcc@{}}
\toprule
Price range & Removed demand $\alpha$ & Removed supply $\beta$\\
\midrule
$p_k<\hat s_j$ & $w_i$ & $0$\\
$\hat s_j\le p_k\le\hat b_i$ & $w_i$ & $w_j$\\
$p_k>\hat b_i$ & $0$ & $w_j$\\
\bottomrule
\end{tabular}
\end{center}
\Needspace{6\baselineskip}
Within each range, we can reuse the original arrays because
\begin{equation}\label{eq:deletion-shift}
\begin{aligned}
 g_k^{\mathrm{del}}(\eta)
 &=\min\{A_k-\alpha-\beta,\ B_k-2\alpha-\eta,\ C_k-2\beta+\eta\}\\
 &=g_k(\eta+\alpha-\beta)-\alpha-\beta .
\end{aligned}
\end{equation}
Query each range at $\eta+\alpha-\beta$, subtract $\alpha+\beta$ and compare the answers. The tree never changes. A pool trade gives at most two ranges.

\paragraph{Computing the external price.}
A second set of arrays uses reported quantities and capacities $a(p_k),c_c(p_k)$. Applying~\eqref{eq:deletion-shift} with $\eta=0$ gives $V_e^*$. If $V_e^*\le64\bar q$, then $p_e=\rho$. Otherwise we recompute $\delta$ after deletion and query the weighted arrays at $\eta=\delta$.

The lowest maximizing price may lie off the grid. By monotonicity, only the interval just before the first maximizing grid point needs a constant-time check. Algorithm~\ref{alg:fast} gives the full query.

\paragraph{Certification.}
For $V_e^*>64\bar q$, we certify price stability over all restorations by requiring the scale interval and center to stay fixed. Lemma~\ref{lem:accepted} makes this sufficient. The test may reject trades whose price would stay fixed, a loss accounted for in Section~\ref{sec:sqrt-loss}.

The test takes constant time after the pricing query. In~\eqref{eq:body-certificate}, the volume endpoints are $V_e^*$ and $V_e^*+2\bar q$. For a private match, the restored imbalance is smallest at $(q'_i,q'_j)=(\hat q_i,\bar q)$ and largest at $(\bar q,\hat q_j)$. Include $C_e$ when forming $I_e$ and omit the pool's term for a pool trade.

\paragraph{Running time.}
Each private match exhausts an order, and each user trades with the pool at most once. Thus $O(N\log N)$ preprocessing suffices for $O(N)$ queries of $O(\log N)$ time each. Appendix~\ref{app:algorithm} gives the one-sided algorithm and the bit complexity analysis.
\begin{theorem}[Computational complexity]\label{thm:time}
Both branches admit an implementation with the guarantees of Theorems~\ref{thm:economic} and~\ref{thm:upper} using $O(N\log(N+1))$ exact ordered-field operations and $O(N)$ records. On rational inputs the bit complexity is polynomial.
\end{theorem}

\FloatBarrier

\section{Conclusion}
We studied uniform-price batch auctions in which buyers and sellers can trade with one another or with a constant-product AMM. When quantities are private, a buyer may try to lower the clearing price by reporting less demand, just as a seller may try to raise it by withholding supply. We asked how much trading volume an exchange must forgo to satisfy IR and WQIC, which together rule out such gains.

Earlier work left open whether an exchange could guarantee a constant fraction of feasible volume in large markets regardless of how widely order sizes vary~\cite{peng2026uniform}. Our mechanism satisfies IR and WQIC for every seed and executes nearly all feasible volume in expectation as $V^*/\bar q$ grows. The expected fraction lost is $O(\sqrt{\bar q/V^*})$. This rate is attainable in $O(N\log N)$ time and is optimal in the worst case under the same requirements.

A practical limitation of our model is the assumption of one order per trader. Even if a batch auction for a permissionless AMM accepts only one order per address, a buyer who controls two addresses can submit one order from each. Splitting an order this way leaves $V^*$ unchanged if the bid and total quantity stay the same. Yet when our mechanism removes one order to compute an external price, the buyer's other order can still influence that price. Can a uniform-price mechanism rule out gains from such splits while preserving IR, WQIC, and the optimal rate of volume loss?

\paragraph{Use of generative AI.}
We used OpenAI Codex to help develop and check mathematical arguments, draft and revise the text and pseudocode, prepare figures, and check references. The authors take responsibility for the content of the paper.
\clearpage
\begingroup
\small\setlength{\bibsep}{2.5pt plus 1pt minus 1pt}
\renewcommand{\bibfont}{\raggedright\interlinepenalty=10000\relax\ifdefined\XeTeXversion\else\setlength{\labelsep}{1.5em}\spaceskip=.4em\fi}
\phantomsection
\addcontentsline{toc}{section}{\refname}
\bibliographystyle{plainnat}
\bibliography{references}
\endgroup
\clearpage
\addtocontents{toc}{\protect\addvspace{.45em}}
\appendix
\section{Pool Feasibility and the Volume Benchmark}\label{app:benchmark}
For $p>0$ the change in the reserve product is $pd(x_0-y_0/p-d)$. Its roots delimit the interval in~\eqref{eq:caps}, on which both reserves are nonnegative. At $p=0$,~\eqref{eq:pool} reduces to $d\le0$.

At a fixed price, $Q_B\le D$ and $Q_S\le S$ give the first bound in~\eqref{eq:volume}. The other two follow from $Q_S\le Q_B+c$ and $Q_B\le Q_S+a$. Matching $\min\{D,S\}$ units privately and trading the excess with the pool up to capacity attains the minimum, including $\min\{D+S,2S\}$ at zero.

Between consecutive points of the grid of limits, $0$ and $\rho$, $F_R$ is nonincreasing below $\rho$ and nondecreasing above it. Weak acceptance makes each endpoint value at least its adjacent limits. Beyond all bids and $\rho$ the volume is zero, so the grid contains a maximizer.

\section{Pricing and Certification}\label{app:mechanism}
A potential edge joins a buyer and a seller or a user and the pool. The incentive proof considers all such edges. The algorithm queries only those with positive overlap.

\subsection{Price Selection}\label{app:price-selection}
Capping $c$ at $H$ costs no feasible volume. Whenever $c>H$, we have $2D+H\ge D+S$ since $S\le N\bar q$. Capping $a$ at $x_0-\varepsilon$ reduces it by at most $\varepsilon\le\bar q$. Execution uses the original capacities.

Add the price $y_0/\varepsilon$ to the grid in Appendix~\ref{app:benchmark}. The same endpoint argument applies to $J$, which is constant beyond this grid. The smallest maximizer can lie between limits, where an increasing capacity term first meets a constant term.

\begin{proof}[Proof of Lemma~\ref{lem:accepted}]
For a buyer of weight $\beta$, fixed $\Theta$ gives $\delta'-\delta=\beta$. The increments in Section~\ref{sec:core-selector} give $J'-J=\beta$ at accepted prices and $J'-J\le\beta$ elsewhere. A seller gives the same bounds with $\delta'-\delta=-\beta$. Summing over added orders preserves optimality at $\pi$ and strict inequality at every lower price.
\end{proof}

\subsection{Trade Certification}\label{app:certification}
For $e=(i,j)$ with $V_e^*>64\bar q$, the extreme restored imbalances $c_-,c_+$ occur at opposite corners of the quantity rectangle. Omit the pool's term for a pool trade. Then
\begin{align*}
c_-&=C_e+4\xi_i\hat q_i-4\xi_j\bar q,&
c_+&=C_e+4\xi_i\bar q-4\xi_j\hat q_j,\\
I_e&=[\min\{C_e,c_-\},\max\{C_e,c_+\}]\,.
\end{align*}

\begin{proof}[Proof of Lemma~\ref{lem:certificate}]
Each bound in~\eqref{eq:volume} increases by at most $2\bar q$ upon restoration, as do $D+S$ and $2S$ at zero. Thus $V^*(R')\in[V_e^*,V_e^*+2\bar q]$. By~\eqref{eq:body-certificate}, every restoration either retains the spot-price rule or shares the scale interval and center of $R_{-E(e)}$. In the latter case Lemma~\ref{lem:accepted} gives $\Sigma(R')=p_e$. Raising $\hat q_k$ for $k\in E(e)$ can only shrink $I_e$, leaving the deletion and all other tests unchanged.
\end{proof}

\section{Proof of Feasibility and Incentives}\label{app:validity}
We establish the per-seed economic properties of Theorem~\ref{thm:economic} for the bilateral rule. Appendix~\ref{app:thin} covers the one-sided rule.

\begin{proof}[Feasibility and WQIC in Theorem~\ref{thm:economic}]
Fix $k$, the seed, all other orders, and $k$'s reported quantity $h$. Suppose that some limit gives $k$ a positive allocation at price $p_h$. Choose an executed edge $e$ incident to $k$. Then $\operatorname{Cert}(e)$ holds and $p_e=p_h$. If there is a second user on $e$, that user's limit accepts $p_h$. Changing $k$'s limit leaves $R_{-E(e)}$ and the quantities on $e$ unchanged, so it changes neither $p_e$ nor the test in~\eqref{eq:body-certificate}. Every new limit accepting $p_h$ therefore gives a restoration of $e$, and Lemma~\ref{lem:certificate} forces the price to remain $p_h$.

At this price, the accepting orders and their priority intervals are unchanged. The test on every edge incident to $k$ is independent of the reported limit, so all limits accepting $p_h$ give the same allocation $Z_h$. If another limit yielded a positive allocation at a different price, a buyer could bid the higher price and a seller could ask the lower price. Applying the preceding argument to each of the two trades would force the same batch to clear at both prices. Hence a limit rejecting $p_h$ gives zero allocation. If no limit yields a positive allocation, set $p_h=Z_h=0$. This proves Lemma~\ref{lem:one-offer}, including the case $p_h=0$ in which a buyer cannot reject the offer. If the true limit accepts $p_h$, a deviation either preserves the outcome or yields zero utility. Otherwise, a buyer has $u\le(b-p_h)z\le0$ and a seller has $u\le(p_h-s)z\le0$ when trading at $p_h$. This proves~\eqref{eq:unit} even for $h>q$.

Now keep the limit fixed and increase $h$ from a report at which $k$ trades at price $p$. Each executed edge incident to $k$ remains certified and forces the price to remain $p$ by Lemma~\ref{lem:certificate}. At that price the user's priority interval has the same left endpoint and a larger right endpoint. Later intervals on the same side may move, but opposite-side intervals stay fixed. Private raw lengths are intersections with those fixed intervals. A buyer's pool length is the length of their interval's intersection with $[S(p),S(p)+a(p)]$, and a seller's with $[D(p),D(p)+c(p)]$; at zero the seller interval is $[D(0),\infty)$. Each intersection length can only increase. Since the old edges remain certified, the final allocation cannot decrease. This proves Lemma~\ref{lem:preserve-fill}. In particular, increasing $h\le q$ to $q$ at the truthful limit gives nonnegative surplus on each additional unit. This proves~\eqref{eq:quantity} for positive initial allocations. For a zero initial allocation it follows from IR.

Raw acceptance and report caps give IR and the caps. Each retained private edge is balanced; retaining a subset of the one-direction pool tail moves net trade toward zero. The feasible net interval contains zero, so the original reserves remain feasible, also at $p=0$. All retained trades use $\pi$.

The finite piecewise algebraic selector, interval test, and priority operations are measurable.
\end{proof}

\begin{example}[Profitable quantity overstatement]\label{ex:overstatement}
Let $\qmax{}=1$, $\qmin{}=1/4$, and $(x_0,y_0)=(1,3)$, so $\rho=3$. Two buyers have true type $(4,1)$. Both sellers have unit cost $1$ and $\lambda=2$; their true quantities are $1/4$ and $1$. Fix any seed. Whether the first seller reports $1/4$ or $1$, the actual optimum is at most $N\qmax{}=4$, so the selector returns $3$. Each private-edge deletion has $\optvol_e+2\qmax{}\le4$, so all raw private edges are retained. The pool has no capacity at its spot price, and all reported supply is matched with the two buyers. The first seller's true utilities are
\begin{equation}
u_j(1,1/4\mid1,1/4)=(3-1)/4=1/2,\qquad
u_j(1,1\mid1,1/4)=3-1-(2-1)(1-1/4)=5/4\,.
\end{equation}
Thus quantity overstatement gains $3/4$, independently of priority and the seed. WQIC permits this deviation.
\end{example}

\section{Proof of the Volume Guarantee}\label{app:upper}
We bound the sampling error, then the losses from certification and price selection for the bilateral rule. Use the draws of Algorithm~\ref{alg:mechanism} and fix $R$ with $V^*>68\bar q$. For smaller volumes~\eqref{eq:upper} follows from $V\ge0$. Write $c_0=\int_0^\infty e^{-t^2/2}\,dt=\sqrt{\pi/2}$.

\subsection{Sampling Error}\label{app:sampling-error}
Let $x_i(p)$ be user $i$'s raw allocation at price $p$ under the priority rule, using the original quantities and pool. The side totals are at most $\optvol{}$. We need a prefix estimate that scales with the total raw allocation on that side, even if much more accepting quantity is submitted. If an accepting prefix has total length $H_k>\optvol{}$, the priority rule allocates at most a fraction $\optvol{}/H_k$ of that prefix before certification. The normalization below reflects that fraction before taking a maximum over all possible accepting prefixes.

For independent fair signs $\chi_i$ and deterministic lengths $\hat q_i\le \qmax{}$, put $H_k=\sum_{i\le k}\hat q_i$, $Z_k=\sum_{i\le k}\chi_i \hat q_i$. For $z\ge0$,
\begin{equation}\label{eq:prefix}
\begin{aligned}
\Prb\left(\max_k\min\{1,\optvol{}/H_k\}(Z_k)_+\ge z\right)
&\le e^{-z^2/(2\qmax{}\optvol{})},\\
\E\max_k\min\{1,\optvol{}/H_k\}(Z_k)_+&\le c_0\sqrt{\qmax{}\optvol{}}\,.
\end{aligned}
\end{equation}
To prove the tail bound, set $\lambda=z/(\qmax{}\optvol{})$. The process $\exp(\lambda Z_k-\lambda^2\qmax{}H_k/2)$ is a nonnegative supermartingale, since $\cosh(\lambda \hat q_i)\le\exp(\lambda^2\qmax{}\hat q_i/2)$. At the first crossing in~\eqref{eq:prefix}, whether $H_k\le \optvol{}$ or $H_k\ge \optvol{}$, its value is at least $\exp(z^2/(2\qmax{}\optvol{}))$. Stopping at the first crossing or the last user proves the tail; integrating proves the expectation.

We also need the difference between a uniform permutation of users and a uniform volume origin. For any fixed side with total length $D$, signs in $[-1,1]$, and a prefix length $B\le D$, let $R(B)$ be its signed length in a uniform permutation of users. Then
\begin{equation}\label{eq:fifo}
\left|\E R(B)-(B/D)\sum_i \hat q_i\chi_i\right|\le2\qmax{}\,.
\end{equation}
For a direct coupling, independently of the original uniform permutation choose user $J$ with probability $\hat q_J/D$ and split their quantity interval at a uniformly chosen position. Move the two pieces to opposite ends of the permutation, preserving the other users' relative order. Conditional on $J$, that remaining order is uniform. Joining the ends gives a uniform cyclic order whose distribution does not depend on $J$. Choosing its segment with probability $\hat q_J/D$ and then a uniform point in that segment therefore gives a uniform volume origin on the circle. The new prefix has the displayed proportional expectation. After removing $J$, the two prefixes have lengths differing by at most $\hat q_J$; the contribution of $J$ differs by at most $\hat q_J$ as well. Their reward difference is at most $2\hat q_J\le2\qmax{}$. Empty-side terms are zero.

First fix the pricing randomness and apply~\eqref{eq:fifo} to the random priority order. On each side with positive accepting quantity, the accepting users form a prefix of the limit-price ranking, say the first $k$ orders. Write $D=H_k$ and $\chi_i=2\xi_i-1$. The total raw allocation on this side $B=\sum_{i\text{ on this side}}x_i(\pi)$ is at most $\min\{D,V^*\}$. Thus $(B/D)Z_k\le\max_{\ell}\min\{1,V^*/H_{\ell}\}(Z_{\ell})_+$. Now average over the pricing randomness, apply~\eqref{eq:prefix}, and add the two sides to obtain
\begin{equation}\label{eq:raw-noise}
\E\sum_i(2\xi_i-1)x_i(\pi )\le2c_0\sqrt{\qmax{}\optvol{}}+4\qmax{}\,.
\end{equation}
There is no independence assumption between $\pi$ and the bits: the prefix maximum already controls every possible selected accepting set.

\subsection{Certification Loss}\label{app:certification-loss}
We separate three experiments: changing an auxiliary bit at a prescribed center, recomputing its rounded center in the original scale interval, and performing the mechanism's full deletion query. Throughout, $x_i(p)$ remains the allocation of user $i$ in the \emph{original unweighted profile} at price $p$, with fixed priority orders. Users with zero auxiliary weight retain their original quantity in this raw-allocation map. Thus $\sum_i x_i(p)=F_R(p)\le \optvol{}$ at every price.

Fix the scale interval $[L,2L)$ containing~$\optvol{}$ and write $\mathcal P_\theta(w)$ for the smallest maximizer of~\eqref{eq:body-score} with prescribed center $\theta$ and tilt $(C(w)-\theta)/2$. The scale interval depends only on $\optvol{},s$, independently of the bits and $U$. Its actual center is $\Theta=\Theta(C)$ from~\eqref{eq:body-rounding}, and $\pi =\mathcal P_\Theta(w)$.

Replace bit $i$ by $a\in\{0,1\}$, keeping the scale interval fixed. Denote the resulting weights, imbalance, rounded center, price, and original-profile allocation by
\begin{equation}
w^{i,a},\quad C_i^a=C(w^{i,a}),\quad
\Theta_i^a=\Theta(C_i^a),\quad
\pi_i^a=\mathcal P_{\Theta_i^a}(w^{i,a}),\quad x_i^a=x_i(\pi_i^a)\,.
\end{equation}
The following indicators and events serve different roles:
\begin{center}
\begin{tabular}{@{}p{.12\linewidth}p{.81\linewidth}@{}}
\toprule
$B_i$ & $\ind\{\xi_i=1,\ i\text{ accepts }\pi ,\ \pi_i^0\ne \pi \}$: the endpoint charged when deletion keeps the scale interval fixed but recomputes the center.\\
$E_i$ & $\{\Theta_i^0\ne\Theta_i^1\}$: the paired bit experiments have different centers.\\
$G_r$ & $[\optvol{}-2\qmax{},\optvol{}+2\qmax{}]\subseteq[L,2L)$: all relevant profiles use the same scale interval.\\
$G_c$ & The actual $C$ is more than $4\qmax{}$ from both boundaries of its rounding cell.\\
\bottomrule
\end{tabular}
\end{center}
Because $\optvol{}>68\qmax{}$, every profile in this interval is above the $64\qmax{}$ selector threshold. When the reduced profile uses the same scale interval, $B_i$ agrees with the comparison in the actual deletion query.

\begin{lemma}[Bit pairing and center correction]\label{lem:bit-pair}
At a prescribed center $\theta$, let $\bar \pi_i^a=\mathcal P_\theta(w^{i,a})$ and $\bar x_i^a=x_i(\bar \pi_i^a)$. Then
\begin{equation}\label{eq:fixed-bit}
\bar x_i^1\ind\{\bar \pi_i^1\ne\bar \pi_i^0\}=\bar x_i^1-\bar x_i^0\,.
\end{equation}
For the recomputed centers, conditional on the other bits, $U$, the scale interval, and priority,
\begin{equation}\label{eq:paired-correction}
\E_{\xi_i}[x_i(\pi )B_i]\le\frac{x_i^1-x_i^0}{2}
+\frac{x_i^0}{2}\ind_{E_i}\,.
\end{equation}
Consequently,
\begin{equation}\label{eq:active-correction}
\E\sum_i x_i(\pi )B_i\le\E\sum_i(2\xi_i-1)x_i(\pi )
+\E\sum_i\xi_i x_i^0\ind_{E_i}\,.
\end{equation}
\end{lemma}
\begin{proof}
If $i$ accepts $\bar \pi_i^0$, Lemma~\ref{lem:accepted} gives $\bar \pi_i^1=\bar \pi_i^0$, and the original-profile allocations coincide. If both prices reject $i$, both allocations are zero. The remaining possible nonzero case is rejection at bit zero and acceptance at bit one, when $\bar x_i^0=0$. These cases prove~\eqref{eq:fixed-bit}; an acceptance-to-rejection change is excluded by the same invariance lemma.

When $E_i$ fails, the two experiments have a common center and~\eqref{eq:fixed-bit} applies. When $E_i$ holds, $B_i$ is zero at bit zero and at most one at bit one, so its conditional charge is at most $x_i^1/2$, the right side of~\eqref{eq:paired-correction}. Finally, $(x_i^1-x_i^0)/2$ is the conditional mean of $(2\xi_i-1)x_i(\pi )$, while $x_i^0$ and $E_i$ are independent of the actual bit $\xi_i$. Thus the mean correction equals $\E[\xi_i x_i^0\ind_{E_i}]$. This proves~\eqref{eq:active-correction} and explains why only actual active bits are charged.
\end{proof}

\begin{lemma}[A shared neighboring-price budget]\label{lem:neighbor-budget}
Fix the actual bits, the scale interval, $U$, and priority. Let
\begin{equation}
r=\operatorname{frac}(C/(2\Delta)-U+1/2),\qquad
\pi^-=\mathcal P_{\Theta-2\Delta}(w),\quad
\pi^+=\mathcal P_{\Theta+2\Delta}(w)\,.
\end{equation}
Since $\Delta>2\qmax{}$, the following bounds hold pointwise, including cell-boundary equalities:
\begin{align}
\sum_{i\in\mathcal B}\xi_i x_i^0\ind_{E_i}
&\le\left(\sum_{i\in\mathcal B}x_i(\pi^-)\right)\ind\{r<2\qmax{}/\Delta\}
\le \optvol{}\ind\{r<2\qmax{}/\Delta\},\label{eq:buyer-neighbor}\\
\sum_{i\in\mathcal S}\xi_i x_i^0\ind_{E_i}
&\le\left(\sum_{i\in\mathcal S}x_i(\pi^+)\right)\ind\{r\ge1-2\qmax{}/\Delta\}
\le \optvol{}\ind\{r\ge1-2\qmax{}/\Delta\}.\label{eq:seller-neighbor}
\end{align}
Conditional on actual bits and the scale interval, uniform $U$ therefore gives
$\E_U\sum_i\xi_i x_i^0\ind_{E_i}\le4\qmax{}\optvol{}/\Delta$.
\end{lemma}
\begin{proof}
For an active buyer, setting their bit to zero subtracts $4\hat q_i$ from $C$. Since $2\hat q_i/\Delta<1$, the rounding integer falls by one exactly when $r<2\hat q_i/\Delta$. On that event $\Theta_i^0=\Theta-2\Delta$. If also $x_i^0>0$, the original user accepts $\pi_i^0$. Restore their weight while keeping this neighboring center fixed. Lemma~\ref{lem:accepted} forces
\begin{equation}
\pi_i^0=\mathcal P_{\Theta-2\Delta}(w)=\pi^-\,.
\end{equation}
Thus every positive summand on the left of~\eqref{eq:buyer-neighbor} is that user's allocation at the same full-profile price $\pi^-$, and all its contributing users lie in the global strip $r<2\qmax{}/\Delta$. Summing a subset of the buyer allocations at $\pi^-$ proves the pointwise bound by $\optvol{}$.

For an active seller, setting their bit to zero adds $4\hat q_i$ to $C$. The rounding integer rises by one exactly when $r\ge1-2\hat q_i/\Delta$. On this event the zero-bit center is $\Theta+2\Delta$, and the same restoration argument identifies $\pi_i^0=\pi^+$ whenever $x_i^0>0$. This proves~\eqref{eq:seller-neighbor}. The strict buyer endpoint and weak seller endpoint follow directly from the floor convention.

Given actual bits and the scale interval, $r$ is uniform on $[0,1)$. Each global strip has length $2\qmax{}/\Delta$. The pointwise bound can be integrated over $U$ even though the neighboring prices and allocations depend on $U$.
\end{proof}
Combining these lemmas with~\eqref{eq:raw-noise} gives
\begin{equation}\label{eq:bad-charge}
\E\sum_i x_i(\pi )B_i\le2c_0\sqrt{\qmax{}\optvol{}}+4\qmax{}+\E(4\qmax{}\optvol{}/\Delta)\,.
\end{equation}

\begin{lemma}[Common parameters imply retained edges]\label{lem:joint-retention}
On $G_r\cap G_c$, every raw private edge whose endpoints have $B_i=B_j=0$ is retained. A raw pool edge is retained when its endpoint has $B_i=0$. For every seed,
\begin{equation}\label{eq:retention-point}
F_R(\pi )-V\le2\sum_i x_i(\pi )B_i+\optvol{}\ind_{G_r^c}+\optvol{}\ind_{G_c^c}\,.
\end{equation}
\end{lemma}
\begin{proof}
For any edge, deletion gives $\optvol_e\in[\optvol{}-2\qmax{},\optvol{}]$, and every upward completion has optimum in $[\optvol_e,\optvol_e+2\qmax{}]\subseteq[\optvol{}-2\qmax{},\optvol{}+2\qmax{}]$. On $G_r$, these all use the original scale interval. Deletion changes $C$ by $-4\xi_i \hat q_i+4\xi_j\hat q_j\in[-4\qmax{},4\qmax{}]$. An upward completion changes the actual $C$ by $4\xi_i(\hat q_i'-\hat q_i)-4\xi_j(\hat q_j'-\hat q_j)$, also in $[-4\qmax{},4\qmax{}]$. On $G_c$ their entire hull lies in the actual rounding cell. The centers after deletion and restoration all equal $\Theta$, so every interval test passes simultaneously.

Raw private endpoints accept $\pi$. If $B_i=B_j=0$, their separate deletions preserve $\pi$; a zero-weight deletion changes no score. On the two good events these comparisons with the scale interval fixed are also the mechanism's actual deletion queries. To show that joint deletion preserves the \emph{smallest} maximizer, let $J_{-ij}$ be its score with the common center. For any $p'<\pi$, the buyer accepts both $p'$ and $\pi$. Adding the buyer raises both scores equally, so the strict smallest-maximizer comparison in the profile with the seller deleted implies $J_{-ij}(p')<J_{-ij}(\pi )$. For $p'>\pi$, instead add the seller, who accepts both prices. The buyer-deleted comparison gives $J_{-ij}(p')\le J_{-ij}(\pi )$. This proves Lemma~\ref{lem:joint-body}. The edge passes certification and the price check. For a positive raw pool edge, single deletion suffices and the direction check already holds.

On the good events, every removed private edge has a charged endpoint. Its two-leg loss is at most twice that endpoint's incident raw length; pool loss has only one leg. Incident lengths are disjoint and sum to $x_i(\pi )$, proving the first term of~\eqref{eq:retention-point}. On a bad event use $0\le V\le F_R(\pi )\le \optvol{}$. This proves the inequality for every seed.
\end{proof}
Under log-uniform $s$,
\begin{equation}\label{eq:row-prob}
\Prb(G_r^c)\le\frac{\log((\optvol{}+2\qmax{})/(\optvol{}-2\qmax{}))}{\log2}\le6\qmax{}/\optvol{}\,.
\end{equation}
Conditional on the scale interval and bits, $\Prb(G_c^c)\le4\qmax{}/\Delta$. Therefore~\eqref{eq:bad-charge} and Lemma~\ref{lem:joint-retention} give the bound in Lemma~\ref{lem:cert-loss}
\begin{equation}\label{eq:retention}
\E[F_R(\pi )-V]\le4c_0\sqrt{\qmax{}\optvol{}}+14\qmax{}+\E(12\qmax{}\optvol{}/\Delta)\,.
\end{equation}

\subsection{Price-Selection Loss}\label{app:price-loss}
Define the auxiliary volumes, also at zero using the capped conventions, by
\begin{align}
F_c(p)&=\min\{D(p)+S(p),2D(p)+c_c(p),2S(p)+a_c(p)\},\nonumber\\
F_c^w(p)&=\min\{D_w(p)+S_w(p),2D_w(p)+c_c(p),2S_w(p)+a_c(p)\}.
\end{align}
These quantities serve only the score analysis; raw execution still uses the original pool. The pool-purchase cap is inactive for original quantities and the pool-sale cap removes at most $\qmax{}$, so $F_c(p)\ge F_R(p)-\qmax{}$. Halving a weighted feasible allocation gives an original-pool feasible allocation, because its net interval is convex and contains zero. Thus $F_c^w(p)\le2\optvol{}$. Also $|J(p)-F_c^w(p)|\le|\delta|$.

Fix an optimal original price $p_*$ before drawing any seed. Since $F_c(p_*)\le \optvol{}$, clipping either accepting side quantity to $\optvol{}$ preserves its optimum: no side of an optimal allocation uses more than the total volume. Write $[z]_T=\min\{z,T\}$. For one side with total $D$, the error $D_w-D$ is symmetric with mean zero and variance at most $\qmax{}D$, so
\begin{equation}
\E(D-D_w)_+=\tfrac12\E|D_w-D|\le\tfrac12\sqrt{\qmax{}D}\,.
\end{equation}
If $D\le \optvol{}$, its expected clipped deficit $\E([D]_{\optvol}-[D_w]_{\optvol})_+$ is at most this bound. If $D>\optvol{}$, concavity gives $[D_w]_{\optvol}\ge(\optvol{}/D)\min\{D_w,D\}$, and therefore
\begin{equation}
\E([D]_{\optvol}-[D_w]_{\optvol})_+
\le (\optvol{}/D)\E(D-D_w)_+
\le (\optvol{}/D)\sqrt{\qmax{}D}/2\le\sqrt{\qmax{}\optvol{}}/2\,.
\end{equation}
The expected clipped deficit is therefore at most $\sqrt{\qmax{}\optvol{}}/2$ on each side. The volume formula is nondecreasing and $2$-Lipschitz in each side quantity. Ignoring positive errors and adding the two deficit bounds gives
\begin{equation}\label{eq:fixed-score}
\E F_c^w(p_*)\ge \optvol{}-\qmax{}-2\sqrt{\qmax{}\optvol{}}\,.
\end{equation}

At a selected price the positive error must be controlled uniformly. Fix a price $p$ and define
\begin{equation}
G_p(d,s)=\min\{d+s,2d+c_c(p),2s+a_c(p)\},\qquad T=2\optvol{}\,.
\end{equation}
Thus $F_c(p)=G_p(D,S)$ and $F_c^w(p)=G_p(D_w,S_w)$. Consider the intermediate accepting totals $(D,S)$, $(D_w,S)$, and $(D_w,S_w)$ at this price. Each coordinate is at most twice its original total. Halving any feasible allocation for such a pair respects the original order capacities and the original pool interval, which is convex and contains zero. Hence each intermediate optimum is at most $2F_R(p)\le T$, also at zero, where the auxiliary interval $[-H,0]$ is contained in the original pool interval. Clipping either total at $T$ leaves these optima unchanged, since each allocated side quantity is at most the total optimum. Monotonicity and the coordinatewise Lipschitz bound now give the pointwise estimate
\begin{align}
(F_c^w(p)-F_R(p))_+
&\le2([D_w]_T-[D]_T)_++2([S_w]_T-[S]_T)_+\nonumber\\
&\le2(D_w-D)_+\ind\{D<T\}+2(S_w-S)_+\ind\{S<T\}\,.
\label{eq:clipped-selected-error}
\end{align}

Rank buyers by decreasing bid and sellers by increasing ask, breaking ties in a fixed order. Put $H_k=\sum_{i\le k}\hat q_i$, $Z_k=\sum_{i\le k}(2\xi_i-1)\hat q_i$, $H_0=Z_0=0$, and $m=\max\{k:H_k\le T\}$. This cutoff is fixed before the bits. Every accepting prefix with total less than $T$ is among $0,\ldots,m$. For $M=\max_{0\le k\le m}Z_k$, after its first crossing of $z>0$ the remaining independent symmetric sum is nonnegative with probability at least $1/2$. Thus
\begin{equation}
\Prb(M\ge z)\le2\Prb(Z_m\ge z),\qquad
\E M\le\E|Z_m|\le\sqrt{\sum_{i\le m}\hat q_i^2}\le\sqrt{\qmax{}T}\,.
\end{equation}
The same bound is zero when $m=0$. Apply it to both sides of~\eqref{eq:clipped-selected-error} to conclude
\begin{equation}\label{eq:selected-score}
\E F_R(\pi )\ge\E F_c^w(\pi )-4\sqrt{2\qmax{}\optvol{}}\,.
\end{equation}
This controls every possible selected price without independence between $\pi$ and the bits or a union bound over prices.

Since $\pi$ maximizes $J$, pointwise $F_c^w(\pi )\ge F_c^w(p_*)-2|\delta|$. Conditional on bits and the scale interval, the continuous phase gives $\E(2|\delta|)=\Delta/2$. Combining~\eqref{eq:fixed-score} and~\eqref{eq:selected-score} gives Lemma~\ref{lem:selection-loss}
\begin{equation}\label{eq:price-loss}
\optvol{}-\E F_R(\pi )\le(2+4\sqrt2)\sqrt{\qmax{}\optvol{}}+\qmax{}+\E(\Delta/2)\,.
\end{equation}
For $t=\Delta/\sqrt{\bar q V^*}\in[2\sqrt2,4]$, convexity gives $t/2+12/t\le4\sqrt2$. Adding~\eqref{eq:retention} and~\eqref{eq:price-loss} proves~\eqref{eq:upper} for the bilateral rule.

\section{Markets with at Most One User on a Side}\label{app:thin}
The bilateral mechanism covers every profile with at least two users on each side, regardless of $\optvol{}/\qmax{}$. Here we give the one-sided rule for $\min\{|\mathcal B|,|\mathcal S|\}\le1$. If both sides are empty, output price $2\rho$ and no trades. Otherwise choose the larger public side as the pricing side, breaking a tie in favor of buyers. Use fixed report-independent priorities on both sides. Execute the following one-sided rule, then execute a return trade of quantity equal to the smaller of the other side's accepting quantity and the pricing side's executed total, allocated in fixed priority order. Because this return trade leaves the pricing-side price and allocations unchanged, each pricing-side user's menu is preserved. The return side sees a fixed price and capacity determined entirely by the other side.

\subsection{The One-Sided Trading Rule}
At capacity $a$, a quadratic grid has adjacent gap of order $\sqrt{\qmax{}a}$. This is the desired discretization-loss scale. Although the public reserve bound may allow many nodes, Appendix~\ref{app:thin-search} locates the clearing node by binary search within the first $2N+4$ nodes.

For buyer pricing, if $x_0\le \qmax{}$, use price $2\rho$ and allocate the full priority prefix of length $\min\{D(2\rho),x_0/2\}$ among accepting buyers. If $x_0>\qmax{}$, choose a phase $\phi\in(0,1)$ and use nodes
\begin{equation}\label{eq:thin-grid}
g_j=\qmax{}(j+\phi)^2/4<x_0,\qquad p_j=y_0/(x_0-g_j),\qquad j=1,\ldots,J\,.
\end{equation}
For each buyer set $j_i=\min\{j:D_{-i}(p_{j+1})<g_j\}$. At the final node, the next-node test uses artificial zero demand. Take $j_*=\min_i j_i$, compute raw priority quotas at $p_{j_*}$ with capacity $g_{j_*}$, and retain only users with $j_i=j_*$, without reallocating removed quotas.

For seller pricing, use public $H_S=(|\mathcal S|+1)\qmax{}$ and nodes $g_j=\qmax{}(j+\phi)^2/4<H_S$, with decreasing prices $p_j=y_0/(x_0+g_j)$. The external index is the first $j$ for which the other sellers' accepting supply at $p_{j+1}$ is less than $g_j$. The final test again uses artificial zero supply. Take the minimum index and apply the same priority filtering. All output prices are finite and strictly positive.

\subsection{Feasibility and Incentives}
In the fixed-price branch the menu and quantity monotonicity are immediate from the maximal priority prefix. For the grid rule, a pricing-side user's external index $j_i$ does not depend on their own reports. Buyer-node prices increase, so a report accepting $p_{j_i}$ also accepts every earlier next-node price $p_{j+1}$, $j<j_i$; seller prices decrease and give the same conclusion. At a fixed quantity $\hat q_i$, all such reports therefore contribute exactly $\hat q_i$ to every earlier test for another user's index. Either an earlier test fails for all these reports, in which case the user is never retained, or none fails and their own $j_i$ pins the actual minimum index. In the latter case they receive the same priority quota at $p_{j_i}$. A report rejecting $p_{j_i}$ cannot execute: retention requires the actual index to equal $j_i$. This gives the fixed-trade-or-zero menu required by~\eqref{eq:unit}, including incorrect quantity reports. Raising a quantity delays other users' first failures; once the user trades, their own external index pins the price and their quota is nondecreasing. This proves~\eqref{eq:quantity}. The return side faces a price and total capacity independent of its reports and satisfies the same menu properties.

The return trade reduces a feasible one-sided pool quantity $t$ to $e\in[0,t]$. For buyer pricing the reserve-product increment is $pe(a(p)-e)\ge0$; for seller pricing it is $pe(c(p)-e)\ge0$. Thus the original pool stays feasible.

\subsection{The Volume Guarantee}
Let $A$ be the one-sided optimum in the chosen direction, and first let $\phi$ be uniform on $(0,1)$. The fixed-price branch will be covered by nonnegative volume. For either grid direction use the local notation $\kappa(t)=\qmax{}t^2/4$ and public limit $C_{\max}$, equal to $x_0$ for buyer pricing and $H_S$ for seller pricing. Let $\mathcal D(c)$ be accepting quantity at the real price corresponding to capacity $c<C_{\max}$: buyer demand at $y_0/(x_0-c)$ or seller supply at $y_0/(x_0+c)$. In both cases $\mathcal D$ is nonincreasing in $c$. The one-sided optimum is
\begin{equation}
A=\max_{0\le c<C_{\max}}\min\{c,\mathcal D(c)\}<C_{\max}\,.
\end{equation}
For buyers, finite bids give an attained optimum strictly below $x_0$. For sellers, $A\le |\mathcal S|\qmax{}<H_S$; any zero-price supply is also executable at the positive price $y_0/(x_0+|\mathcal S|\qmax{})$, and capacities above $|\mathcal S|\qmax{}$ cannot improve the optimum. Thus the finite grid limit does not truncate the original-pool one-sided benchmark.

Extend only the next-node test by $\widetilde{\mathcal D}(c)=0$ for $c\ge C_{\max}$, keeping $\widetilde{\mathcal D}=\mathcal D$ below the limit. Put
\begin{equation}
f(t)=\widetilde{\mathcal D}(\kappa(t+1))-\kappa(t),\qquad
\mathcal I=\{t\ge1:\kappa(t)<C_{\max},\ 0\le f(t)<\qmax{}\}\,.
\end{equation}
The function $f$ is strictly decreasing, with decrease at least $\kappa(t_2)-\kappa(t_1)$ between $t_1<t_2$, so $\mathcal I$ is an interval, possibly empty. At the selected node $t=j+\phi$, some user's first external failure gives
\begin{equation}
\widetilde{\mathcal D}(\kappa(t+1))-\hat q_i\eta_i<\kappa(t),
\qquad f(t)<\hat q_i\eta_i\le \qmax{}\,,
\end{equation}
where $\eta_i$ indicates acceptance at the next real node and is zero for a sentinel. Hence outside $\mathcal I$ the selected point satisfies $f(t)<0$. All external tests then fail at $j$, none failed earlier, and every accepting user is retained.

For any real capacity $c<C_{\max}$,
\begin{equation}\label{eq:thin-comparison}
A\le\max\{c,\mathcal D(c)\}\,:
\end{equation}
candidate capacities at most $c$ execute at most $c$, and those above $c$ execute at most $\mathcal D(c)$ by monotonicity. Outside the bad window, if the next node is real, $f(t)<0$ and this comparison give $A\le\kappa(t+1)$. If it is a sentinel, instead use $A<C_{\max}\le\kappa(t+1)$.

If capacity binds, raw volume is $F=\kappa(t)\le A$. Therefore
\begin{equation}
A-F\le\kappa(t+1)-\kappa(t)=\sqrt{\qmax{}F}+\qmax{}/4\le\sqrt{\qmax{}A}+\qmax{}/4\,.
\end{equation}
If demand binds, $F=\mathcal D(\kappa(t))\le\kappa(t)$ and~\eqref{eq:thin-comparison} gives $A\le\kappa(t)$. For $j>1$, no earlier external test failed, so $F\ge\kappa(t-1)$. Since also $F\le A$,
\begin{equation}
A-F\le\kappa(t)-\kappa(t-1)=\sqrt{\qmax{}\kappa(t-1)}+\qmax{}/4
\le\sqrt{\qmax{}A}+\qmax{}/4\,.
\end{equation}
For $j=1$, $A\le\kappa(t)\le \qmax{}$, so $A-F\le A\le\sqrt{\qmax{}A}$. Outside the bad window, volume is consequently at least $A-\sqrt{\qmax{}A}-\qmax{}/4$.

If $A\ge4\qmax{}$, put $z=2\sqrt{A/\qmax{}}$. For $t\in\mathcal I$ the next node is real, since a sentinel would give $f(t)<0$. Applying~\eqref{eq:thin-comparison} there gives $A\le\max\{\kappa(t+1),\kappa(t)+\qmax{}\}$. If $t<3$, both terms are below $4\qmax{}$, a contradiction. Thus $t\ge3$, where $\kappa(t+1)\ge\kappa(t)+\qmax{}$, proving $A\le\kappa(t+1)$ and $t\ge z-1$. For any $t_1<t_2$ in $\mathcal I$,
\begin{equation}
\kappa(t_2)-\kappa(t_1)\le f(t_1)-f(t_2)<\qmax{}\,.
\end{equation}
Since $\kappa'(t)\ge \qmax{}(z-1)/2$ on this interval, its length is at most $2/(z-1)$. A phase can be bad only in the modulo-one projection of $\mathcal I$, whose measure is at most its length even if different nodes have overlapping projections. Hence
\begin{equation}
A\Prb(\text{bad phase})\le\frac{\qmax{}z^2}{2(z-1)}\le\sqrt{\qmax{}A}+\qmax{}\,.
\end{equation}
The expected pricing-side volume is at least $A-2\sqrt{\qmax{}A}-5\qmax{}/4$. For $A<4\qmax{}$, or the fixed-price $x_0\le \qmax{}$ branch, this bound follows from nonnegative volume.

Suppose the public larger side is buyers. If an optimal allocation has buyer excess, retaining that excess is a feasible one-sided allocation, of volume at least $\optvol{}-2|\mathcal S|\qmax{}$. If its excess is instead on the seller side, then $\optvol{}\le2|\mathcal S|\qmax{}$ and the same bound follows from $A\ge0$. The seller-pricing case is symmetric. Thus the chosen public direction always has $A\ge \optvol{}-2\min\{|\mathcal B|,|\mathcal S|\}\qmax{}$ and $A\le \optvol{}$. Return trades only add volume. The continuous one-sided volume loss is consequently at most $2\sqrt{\qmax{}\optvol{}}+13\qmax{}/4$.

\section{Volume under Strategic Reports}\label{app:true-volume}

To bound the effect of misreports, it suffices to measure the shortfall in accepting demand and supply at a single price that was optimal for the true types.

\begin{proposition}[Volume at a fixed true profile]\label{prop:true-volume}
Fix true types~$\mathbf t$, reports~$\hat{\mathbf t}$, and a price~$p^*$ attaining~$V^*(\mathbf t)$. Let $D_R(p)$ and $S_R(p)$ denote the accepting demand and supply of profile~$R$. At~$p^*$, put
\begin{align*}
\Delta_B &= \bigl[D_{\mathbf t}(p^*)-D_{\hat{\mathbf t}}(p^*)\bigr]_+\,,&
\Delta_S &= \bigl[S_{\mathbf t}(p^*)-S_{\hat{\mathbf t}}(p^*)\bigr]_+\,.
\end{align*}
With $\Lambda=2\max\{\Delta_B,\Delta_S\}$, we have $V^*(\hat{\mathbf t})\ge V^*(\mathbf t)-\Lambda$, and the mechanism in Theorem~\ref{thm:upper} satisfies
\begin{equation}\label{eq:true-volume}
\E_\omega V_M(\hat{\mathbf t},\omega)
\ge \bigl[V^*(\mathbf t)-\Lambda-c_*\sqrt{\bar q V^*(\mathbf t)}-15\bar q\bigr]_+\,.
\end{equation}
\end{proposition}

\begin{proof}[Proof of Proposition~\ref{prop:true-volume}]
At~$p^*>0$, replacing the true profile by the reported one reduces the three upper bounds in~\eqref{eq:volume} by at most $\Delta_B+\Delta_S$, $2\Delta_B$, and $2\Delta_S$, respectively. All three losses are at most~$\Lambda$. At~$p^*=0$, the two bounds are $D+S$ and $2S$, so the same estimate holds. Taking the minimum and then optimizing over prices on the reported profile gives $V^*(\hat{\mathbf t})\ge [V^*(\mathbf t)-\Lambda]_+$.

Write $\psi(w)=[w-c_*\sqrt{\bar q w}-15\bar q]_+$. For $w>0$, the identity $\psi(w)=w[1-c_*\sqrt{\bar q/w}-15\bar q/w]_+$ expresses $\psi$ as the product of two nonnegative nondecreasing functions. Since $\psi(0)=0$, Theorem~\ref{thm:upper} gives $\E_\omega V_M(\hat{\mathbf t},\omega)\ge\psi([V^*(\mathbf t)-\Lambda]_+)$. Bounding the square root in this last expression by $\sqrt{\bar q V^*(\mathbf t)}$ gives~\eqref{eq:true-volume}.
\end{proof}

With truthful limits, the accepting sets coincide at every price. Each deficit is then at most the sum of quantity understatements on its side, so~\eqref{eq:true-volume} holds with $\Lambda$ replaced by $2\sum_k(q_k-\hat q_k)_+$. In particular, if no one understates quantity, $\Lambda=0$ and the original guarantee carries over to $V^*(\mathbf t)$.

The guarantee counts all executed units. If we count only units within true targets, the report caps imply, for every seed,
\begin{equation*}
\sum_k\min\{z_k,q_k\}
=V_M(\hat{\mathbf t},\omega)-\sum_k(z_k-q_k)_+
\ge V_M(\hat{\mathbf t},\omega)-\sum_k(\hat q_k-q_k)_+\,.
\end{equation*}

This correction is at most $N\eta\bar q$ if every $q_k\ge(1-\eta)\bar q$ for $\eta\in[0,1]$. For a seller with $\pi<\lambda_js_j$ and nonnegative true utility,~\eqref{eq:utilities} also gives $(z_j-q_j)_+\le(\pi-s_j)_+q_j/(\lambda_js_j-\pi)$. This limits excess sales but does not rule out profitable overstatement.

\paragraph{Equilibrium volume.}
Even with truthful quantities, equilibrium volume can be zero while the true optimum is arbitrarily large. Take $n\ge2$ buyers of type $(4\rho,\bar q)$ and $n$ sellers of type $(\rho/2,\bar q)$. At $\rho$ all can trade, so $V^*(\mathbf t)=2n\bar q$. Truthful reporting is a Nash equilibrium for every seed by IR and WQIC, since no user can overstate quantity.

Bids of zero and asks of $2\rho$ give a second equilibrium for every seed. The pool directions in~\eqref{eq:caps} imply zero reported optimum. Changing one order raises it by at most $2\bar q$ by~\eqref{eq:volume} and its zero-price counterpart. Since $2\bar q\le64\bar q$, Section~\ref{sec:core-selector} keeps the price at $\rho$. All other users reject this price and the pool has zero capacity, so the deviator still trades nothing.

\section{Proof of the WQIC Lower Bound}\label{app:lower}
We prove Theorem~\ref{thm:lower}. The argument first identifies a restriction on buyers' menus, then uses it to limit price changes along a family of profiles.

\subsection{Buyer Menus under WQIC}\label{app:buyer-menus}
Condition~\eqref{eq:unit} restricts bids even when the reported quantity exceeds the true target. Once a buyer reaches that target, additional units have no value. This observation lets us rule out a second positive allocation at a different price.

\begin{proof}[Proof of Lemma~\ref{lem:menu}]
Evaluate types with true quantity $h$. IR and~\eqref{eq:unit} give ordinary single-parameter IC, so $z$ is nondecreasing and, for $0\le a<b$,
\begin{equation}\label{eq:menu-ic}
a[z(b)-z(a)]\le t(b)-t(a)\le b[z(b)-z(a)]\,.
\end{equation}
The truthful utility $U(v)=vz(v)-t(v)$ is nonnegative and $h$-Lipschitz, hence continuous.

If $a>0$ and $z(a)\ge\qmin{}$, take $b>a$ and true quantity $q=z(a)$. This is legal because $\qmin{}\le z(a)\le h\le \qmax{}$, including the boundary $z(a)=\qmin{}$. IR for true type $(a,h)$ gives $t(a)\le a z(a)$. Thus at quantity report $h$, bidding $a$ gives true type $(b,q)$ utility at least $(b-a)q>0$, making the zero term in~\eqref{eq:unit} irrelevant. Reporting $b$ gives saturated utility $bq-t(b)$. Condition~\eqref{eq:unit} forces $t(b)\le t(a)$; then~\eqref{eq:menu-ic} forces $z(b)=z(a)$ and equal payments. Consequently all positive bids with allocation at least $\qmin{}$ have the same allocation $Z>\qmin{}$ and payment $T$. Set $p_c=\inf\{v>0:z(v)\ge\qmin{}\}$. This is finite by hypothesis. The same rigidity argument excludes a lower tier at a positive bid of allocation exactly $\qmin{}$, so monotonicity gives allocation $Z$ above $p_c$ and allocations below $\qmin{}$ below $p_c$; continuity gives $U(p_c)=p_c Z-T$.

Suppose $p_c>0$ and some $a<p_c$ has positive allocation. IC gives $U(p_c)\ge U(a)+(p_c-a)z(a)>0$. For $0<w<p_c<v$, evaluate true type $(v,\qmin{})$ at quantity report $h$. Reporting $w$ has utility $U(w)+(v-w)z(w)$, tending to $U(p_c)>0$ as $w\uparrow p_c,v\downarrow p_c$. Reporting $v$ has utility $v\qmin{}-T$. Since $z(w)\le h$, continuity of $U$ makes the deviating utility positive for sufficiently close $w,v$. Applying condition~\eqref{eq:unit} and then taking $w\uparrow p_c,v\downarrow p_c$ gives $p_c\qmin{}-T\ge p_c Z-T$, a contradiction. Thus allocation below $p_c$ is zero, $U(p_c)=0$, and $T=p_c Z$.

Still assuming $p_c>0$, an allocation $0<z(p_c)<\qmin{}$ would cost $p_c z(p_c)$ by continuity. For true type $(v,\qmin{})$ with $v>p_c$, reporting $p_c$ gives $(v-p_c)z(p_c)>0$, while reporting $v$ gives $v\qmin{}-p_c Z$, which is negative for $v$ sufficiently close to $p_c$. This violates~\eqref{eq:unit}. An intermediate allocation in $[\qmin{},Z)$ is excluded by the earlier rigidity argument. If $p_c=0$, nonnegative payments and zero-value IR imply $U(0)=t(0)=0$; continuity yields $T=0$ and monotonicity gives $z(0)\le Z$.
\end{proof}

\begin{proof}[Proof of Lemma~\ref{lem:direction}]
For true type $(b,h')$, quantity understatement protection gives $(b-p')Z'\ge(b-p)Z>0$. If $p'>p$, this implies $p'<b$ and $Z'>Z>\qmin{}$. Lemma~\ref{lem:menu} then identifies the two menus' thresholds as $p$ and $p'$. Choose $v\in(p,p')$. True type $(v,h')$ receives zero at quantity $h'$ but obtains positive utility by reporting quantity $h$ while keeping the bid at $v$, contradicting~\eqref{eq:quantity}.
\end{proof}

\subsection{The Lower-Bound Instances}\label{app:lower-family}
We use $\Theta(m)$ quantity changes among $\Theta(m^2)$ possible buyers. A buyer that can trigger an upward price crossing must previously miss $\Theta(\qmax{})$ units. The chance of drawing such a buyer is therefore controlled by missing volume divided by the remaining population; summing over the changes will force loss of order $m\qmax{}=\Theta(\sqrt{\qmax{}\optvol{}})$.

Fix $m,\qmax{}$, set $h=\qmax{}/2$, $\qmin{}=\qmax{}/4$, $n=64m^2$, $K=4m$, and
\begin{equation}
A=(n/4+2m)\qmax{},\qquad (x_0,y_0)=(3A/2,3A/4)\,.
\end{equation}
All sellers have $\lambda=2$. There are $n$ high buyers of value $3$; exactly $k$ have quantity $\qmax{}$, and the others have quantity $h$, where $0\le k\le K$. Include every choice of these $k$ labels. The fixed groups are those of Table~\ref{tab:lower-family}. Write their totals as $D_{\rm low}=2m\bar q$, $S_0=n\bar q/4$, and $S_{\rm high}=m\bar q$. High demand is $D_k=(n/2+k/2)\qmax{}$. Both sides remain heterogeneous even at $m=1,k=0$. All users retain the full report domain; only the evaluated true profiles belong to this finite family.

The spot price is $1/2$, and $a(1)=3A/4$, $a(3/2)=A$, $a(2)=9A/8$. The price regions have the following volumes:
\begin{center}
\begin{tabular}{@{}llp{.52\linewidth}@{}}
\toprule
Price & $F(p)$ or upper bound & Reason\\
\midrule
$0\le p<1$ & $F(p)\le3A/4$ & No accepting sellers; the pool can only supply the stated volume.\\
$1\le p\le3/2$ & $2S_0+a(p)$ & Net demand $A+k\qmax{}/2$ is at least $a(p)$.\\
$3/2<p<2$ & $D_k+S_0$ & Net demand satisfies $0<D_k-S_0\le A<a(p)$.\\
$2\le p\le3$ & $D_k+S_0+S_{\rm high}$ & Net demand is positive and at most $(n/4+m)\qmax{}<9A/8$.\\
$p>3$ & $0$ & No buyers, and the pool cannot buy.\\
\bottomrule
\end{tabular}
\end{center}
Weak acceptance at $3/2$ and $2$ gives the exact full-axis benchmarks
\begin{equation}\label{eq:family-w}
\optvol_k=\max\{L_*,H_k^*\},\qquad
L_*=(3n/4+2m)\qmax{},\quad H_k^*=(3n/4+m+k/2)\qmax{}\,.
\end{equation}
Without the pool, all sellers can trade at price $2$, so $\vpriv(R_k)=(n/2+2m)\qmax{}$. Consequently $\optvol_k\le51m^2\qmax{}$ and $\optvol_k-\vpriv(R_k)\ge16m^2\qmax{}\ge16\optvol_k/51$.

\subsection{Proof of the Lower Bound}\label{app:crossing-proof}
\begin{proof}[Proof of Theorem~\ref{thm:lower}]
Draw a uniform permutation $\sigma$ of the high-buyer labels independently of the mechanism seed, only as a proof device. Profile $R_k$ raises the first $k$ quantities to $\qmax{}$. Couple all profiles using the same mechanism seed $\omega$. Let
\begin{equation}
\eta_k=\optvol_k-\E_{\sigma,\omega}V_k,\qquad
u_k=\Prb_{\sigma,\omega}(\pi_k<2),\qquad
J_k=\sum_{\text{high buyers }i}(q_i^k-z_i^k)\,.
\end{equation}
Conditional on $R_k,\omega$, the next changed user is uniform among the $n-k$ remaining small-quantity labels. The mechanism sees neither the permutation order nor its unrevealed suffix. If $\pi_k<2\le \pi_{k+1}$, Lemma~\ref{lem:direction} implies that this user's old allocation was at most $\qmin{}$. Their deficit is at least $h-\qmin{}=\qmax{}/4$. Writing $i_{k+1}$ for that next user, the event inclusion is
\begin{equation}
\{\pi_k<2\le \pi_{k+1}\}\subseteq\{\pi_k<2,\ z_{i_{k+1}}^k\le\qmin{}\}\,.
\end{equation}
The decrease $u_k-u_{k+1}$ is at most the probability of a low-to-high crossing. Hence
\begin{equation}\label{eq:flow}
(u_k-u_{k+1})_+\le
\frac{4\E[J_k\ind\{\pi_k<2\}]}{(n-k)\qmax{}}\,.
\end{equation}
At a price below $2$, truthful IR excludes high sellers. Even allowing all low buyers to replace missing high demand,
\begin{equation}
V_k\le D_k-J_k+D_{\rm low}+S_0=L_*+k\qmax{}/2-J_k\le \optvol_k+k\qmax{}/2-J_k\,.
\end{equation}
Multiplying by $\ind\{\pi_k<2\}$ gives $J_k\ind\{\pi_k<2\}\le(\optvol_k-V_k)\ind\{\pi_k<2\}+(k\qmax{}/2)\ind\{\pi_k<2\}$. Since $\optvol_k-V_k\ge0$ on every seed, $\E[J_k\ind\{\pi_k<2\}]\le\eta_k+k\qmax{}/2$. Substitution in~\eqref{eq:flow} gives
\begin{equation}\label{eq:flow-budget}
(u_k-u_{k+1})_+\le\frac{4\eta_k/\qmax{}+2k}{n-k}\,.
\end{equation}
Suppose every fixed labeled profile had expected loss less than $m\qmax{}/4$. Then every $\eta_k<m\qmax{}/4$. At layer zero, choosing $p\ge2$ loses at least $m\qmax{}$, so $u_0>3/4$. At layer $K$, choosing $p<2$ loses at least $m\qmax{}$, so $u_K<1/4$. Summing~\eqref{eq:flow-budget} over the $K$ steps gives
\begin{equation}
\frac12<u_0-u_K
\le\sum_{k=0}^{K-1}(u_k-u_{k+1})_+
<\sum_{k=0}^{K-1}\frac{m+2k}{n-k}
\le\frac{20m^2-4m}{64m^2-4m+1}<\frac13\,,
\end{equation}
a contradiction: efficient endpoints require a constant decrease in low-price probability, but the assumed deficits cannot pay for enough transitions. Some fixed profile therefore has loss at least $m\qmax{}/4$. Its selection precedes $\omega$. The benchmark bounds above give all clauses of~\eqref{eq:lower}.
\end{proof}

\subsection{A Lower Bound from Quantity Withholding Alone}\label{app:quantity-only}
The menu proof uses WQIC's protection at overstated quantities, but the square-root order also follows from a weaker restriction on quantity withholding. The following result separates these two facts.
\begin{proposition}[Loss from quantity withholding alone]\label{prop:quantity-only-lower}
Theorem~\ref{thm:lower} remains valid with only the buyers' quantity-understatement condition~\eqref{eq:quantity} in place of WQIC, except that the lower bound $1/2$ on compatible private unit surplus is replaced by strict positivity.
\end{proposition}
In particular, the bound applies when the only incentive requirement is that no buyer can gain by changing their own bid and quantity subject to $\hat q\le q$. Its proof follows the same sequence of quantity increases, but accumulates the buyers' remaining unit surplus along the entire path instead of using a posted-price menu. The minimum surplus $4^{-4m}/4$ decays exponentially in $\sqrt N$, although its binary encoding needs only $O(\sqrt N)$ bits. Whether the quantity-only bound can retain a fixed positive surplus gap and the fixed fractional pool contribution is not resolved by this construction.

\begin{proof}[Proof of Proposition~\ref{prop:quantity-only-lower}]
Use the family in Appendix~\ref{app:lower-family}, replacing the high buyers' value $3$ by $b=2+\epsilon_m$, where $\epsilon_m=4^{-K}/4$ and $K=4m$. The price interval $[2,3]$ in the price table of Appendix~\ref{app:lower-family} becomes $[2,b]$, and volume is zero above $b$; all other intervals are unchanged. Thus~\eqref{eq:family-w} and its pool-contribution bound still hold. Every compatible private surplus is positive, with minimum $\epsilon_m=2^{-(8m+2)}$. The total user count is $N=96m^2+6m-3$, so this gap has an $O(\sqrt N)$-bit rational encoding.

Draw the same independent uniform permutation of high buyers and couple all profiles with one mechanism seed. Write $\eta_k=V_k^*-\E V_k$, and suppose that every fixed labeled profile has expected loss less than $m\bar q/4$. Then $\eta_k<m\bar q/4$ for every layer. At layer zero, every price above $3/2$ loses at least $m\bar q$, while at layer $K$ every price below $2$ loses at least $m\bar q$. Consequently the event
\begin{equation*}
E=\{\pi_0\le3/2,\ \pi_K\ge2\}
\end{equation*}
has probability greater than $1/2$.

Fix a path in $E$, and let $t$ be its first index with $\pi_t\ge2$. If the buyer changed at every step $k<t$ had old allocation $z_{i_{k+1}}^k\ge\bar q/4$, apply quantity-understatement protection to their true type $(b,\bar q)$ and lower report $h=\bar q/2$. Report caps give
\begin{equation*}
(b-\pi_{k+1})z_{i_{k+1}}^{k+1}
\ge (b-\pi_k)z_{i_{k+1}}^k>0,
\qquad z_{i_{k+1}}^{k+1}\le\bar q\,.
\end{equation*}
The new unit surplus is positive, so these inequalities imply
$b-\pi_{k+1}\ge(b-\pi_k)/4$. Iterating gives
$b-\pi_t\ge(1/2)4^{-K}>\epsilon_m$, contrary to $\pi_t\ge2$.
Therefore
\begin{equation*}
E\subseteq\bigcup_{k=0}^{K-1}B_k,
\qquad B_k=\{\pi_k<2,\ z_{i_{k+1}}^k<\bar q/4\}\,.
\end{equation*}
This argument uses only same-value quantity understatements, and allows arbitrary price reversals before the first crossing.

Conditional on the old profile and seed, the next buyer is uniform among the $n-k$ remaining small-quantity buyers. Each buyer counted in $B_k$ has deficit greater than $\bar q/4$. As in the deficit calculation preceding~\eqref{eq:flow-budget}, at a price below $2$ the high sellers cannot execute, and low buyers replace at most $2m\bar q$ units. Hence
\begin{equation*}
\Prb(B_k)\le\frac{4\eta_k/\bar q+2k}{n-k},\qquad
\Prb(E)\le\sum_{k=0}^{K-1}\Prb(B_k)
<\frac{20m^2-4m}{64m^2-4m+1}<\frac13\,,
\end{equation*}
contradicting $\Prb(E)>1/2$. Some fixed labeled profile therefore has the claimed expected loss. Sellers are never asked to deviate, and every evaluated seller executes within their reported true quantity, so the proof applies to the finite-penalty model of Section~\ref{sec:model} without any seller incentive assumption.
\end{proof}

Both constructions fix $\gamma=4$. How does the loss change as $\gamma$ approaches one and the scope for quantity manipulation shrinks, if the gain from pool access $V^*-V^{*,0}$ must remain at least a fixed fraction of $V^*$? Appendix~\ref{sec:small-volume} addresses a different limit, in which optimal volume is comparable to a single order.

\section{Positive Volume at a Fixed Thickness}\label{app:small-volume}

\subsection{When Is a Positive Fraction Attainable?}\label{sec:small-volume}

By varying their common quantity, a single compatible buyer and seller can generate any optimal volume between~$2\underline q$ and~$2\bar q$ by trading privately. If both limit prices approach the spot price, the pool can absorb arbitrarily little imbalance throughout their trading interval. Below~$2\underline q$, a compatible pair would already exceed the benchmark, so every feasible IR trade is with the pool. These observations lead to different guarantees on either side of the smallest private match.

\begin{theorem}[Positive volume at a fixed thickness]\label{thm:small-volume}
Fix~$\gamma=\bar q/\underline q$ and write~$\tau=V^*/\bar q$ for the thickness of a submitted profile, where~$V^*=V^*(\hat{\mathbf t})$. On the full market domain, a strictly positive lower bound for~$\E V/V^*$, uniform over all profiles at a given~$\tau>0$, is attainable exactly when
\begin{equation*}
0<\tau<2/\gamma \qquad\text{or}\qquad \tau>2\,.
\end{equation*}
Take either ex-post WQIC or ex-post full IC, together with feasibility, report caps, uniform pricing, and ex-post IR. The characterization holds for each class. In the first interval a public lottery over pool capacities gives
\begin{equation*}
\E V\ \ge\ \frac{\min\{V^*,\underline q\}^{2}}{4\underline q}\,.
\end{equation*}
On the closed interval~$[2/\gamma,2]$ the infimum of the expected fraction is zero for every admissible mechanism, even with a fixed positive pool and fixed positive numbers of buyers and sellers.
\end{theorem}

We prove the columns of Table~\ref{tab:thickness} in order. The key to the middle range is that the pool's capacity vanishes as prices approach spot. In the limit, four incentive comparisons then multiply any common lower bound on expected seller allocations by $4/3$.
\subsection{A Lottery over Pool Capacities}\label{app:capacity-lottery}

Assign quantity~$\underline q$ to every order, independently of the user's quantity report. If both sides are nonempty, choose a side with equal probabilities. If only one side is nonempty, choose it, and if the profile has no users, execute zero. For the buyer side draw~$c$ uniformly from~$(0,\min\{x_0,\underline q\})$ and post~$p=y_0/(x_0-c)$. For the seller side draw~$c$ uniformly from~$(0,\underline q)$ and post~$p=y_0/(x_0+c)$. In both cases the pool can trade~$c$ in the chosen direction by~\eqref{eq:caps}. Match accepting buyers and sellers in fixed priority orders, then fill up to~$c$ units of unmatched orders on the chosen side against the pool.

Fix the draw and the other reports. On the chosen side, the total opposite-side accepting quantity plus~$c$ determines the amount available to fill orders. On the other side, only the chosen side's accepting quantity is available. In either queue a user's allocation upon acceptance depends only on the available amount and the accepting orders ahead of them. Thus the user faces a fixed price and a fixed allocation upon acceptance, and receives zero upon rejection. Their allocation is at most~$\underline q$, hence within their true target and reported cap. Truthfully reporting their unit value or cost maximizes utility for every quantity report, and changing the quantity report has no effect. This proves full IC, both clauses of WQIC, and IR for each realization. Private matches have zero net flow, and the pool's net trade lies between zero and its capacity at the posted price.

Suppose a feasible allocation that is IR for the submitted orders executes volume~$v>0$ entirely against the pool in one direction. At its execution price the pool can trade~$v$ in that direction and at least one user accepts. For every~$0<c<\min\{v,\underline q\}$, the price for capacity~$c$ is weakly more favorable to that user. For buyers this follows because~$y_0/(x_0-c)$ increases with~$c$, and for sellers because~$y_0/(x_0+c)$ decreases with~$c$. The same comparison holds for sellers whose original execution price was zero. The projected accepting quantity is therefore at least~$\underline q$. Matching and then filling against the pool executes at least~$c$ units on this side, even if there are accepting users opposite it. The capacity draw has upper endpoint~$C\le\underline q$, with~$C\ge\min\{v,\underline q\}$ since every feasible net purchase by buyers is strictly less than~$x_0$. The chosen direction has probability at least~$1/2$, so
\begin{equation}
\E V\ \ge\ \frac12\int_0^{\min\{v,\underline q\}}\frac{c}{C}\,dc\ \ge\ \frac{\min\{v,\underline q\}^{2}}{4\underline q}\,.\label{eq:capacity-lottery}
\end{equation}

If~$0<V^*<2\underline q$, no buyer's bid reaches any seller's ask. Otherwise the pair could trade~$\underline q$ privately at either endpoint of its price interval. At an optimal price only one side executes, so~\eqref{eq:capacity-lottery} applies with~$v=V^*$. Dividing by~$V^*$ gives the positive fraction~$\min\{\gamma \tau,1\}^2/(4\gamma \tau)$.

\subsection{Private Matches near the Spot Price}\label{app:near-spot}

Fix the pool~$(x_0,y_0)$, its spot price~$\rho=y_0/x_0$, positive numbers of buyers and sellers, and any~$q_0\in[\underline q,\bar q]$. Give every user quantity~$q_0$. One active buyer bids~$b=\rho+\epsilon t$ and one active seller asks~$s=\rho+\epsilon u$, with~$0<\epsilon\le1$ and~$1\le u<t\le2$. Give the other buyers value zero and the other sellers a common cost greater than~$\rho+2$. At prices at most~$\rho$, all sellers reject and the pool cannot supply asset. At prices above~$b$, all buyers reject and the pool cannot absorb asset. Thus every positive execution occurs at~$\rho<p\le b$, and only the active pair can trade. Matching both at~$q_0$ is feasible, so every such profile has~$V^*=2q_0$. For its realized allocations~$z_B,z_S$, the pool constraint gives
\begin{equation*}
0\le z_B-z_S\le a_\epsilon:=x_0-\frac{y_0}{\rho+2\epsilon}\,,\qquad a_\epsilon\longrightarrow0\,.
\end{equation*}

With quantities fixed at their true targets, either incentive requirement together with IR gives incentive compatibility in expectation for limit prices. Write~$X(t,u)=\mathbb E z_B$ and~$Y(t,u)=\mathbb E z_S$, suppressing~$\epsilon$. For a fixed pair~$u<t$, set~$r=(t-u)/3$, $t_1=u+r$ and~$t_2=u+2r$. Write~$U_B,U_S$ for expected truthful utilities at~$(t,u)$. A buyer of type~$t$ can imitate~$t_2$, and one of type~$t_2$ can imitate~$t_1$. Changing the true type by one step changes the utility of any fixed outcome by~$\epsilon r z_B$. More explicitly, with expected buyer utility written as a function of the bid and the ask,
\begin{align*}
U_B(t,u)&\ge U_B(t_2,u)+\epsilon rX(t_2,u),\\
U_B(t_2,u)&\ge U_B(t_1,u)+\epsilon rX(t_1,u)\,.
\end{align*}
Using IR at~$(t_1,u)$ gives the first inequality below. For the second, the seller moves from~$u$ to~$t_1$ and then to~$t_2$ and we use IR at~$(t,t_2)$.
\begin{align*}
U_B/\epsilon&\ge r\bigl(X(t_1,u)+X(t_2,u)\bigr)\,,\\
U_S/\epsilon&\ge r\bigl(Y(t,t_1)+Y(t,t_2)\bigr)\,.
\end{align*}
Uniform pricing gives~$U_B+U_S=\mathbb E[(b-s)z_S+(b-p)(z_B-z_S)]$. The second term inside the expectation is at most~$2\epsilon a_\epsilon$. Adding the incentive inequalities and using~$X\ge Y$ therefore gives
\begin{equation*}
Y(t,u)\ \ge\ \frac{Y(t_1,u)+Y(t_2,u)+Y(t,t_1)+Y(t,t_2)}{3}-\frac{2a_\epsilon}{t-u}\,.
\end{equation*}

Suppose the expected fraction were at least~$\alpha>0$ on all these profiles. Then~$X+Y\ge2\alpha q_0$ and~$X-Y\le a_\epsilon$, so every fixed pair~$u<t$ satisfies~$\liminf_{\epsilon\downarrow0}Y(t,u)\ge\alpha q_0$. If a lower bound~$L$ holds for all these lower limits, the last display gives~$4L/3$ for each fixed pair, since it uses only four fixed pairs and~$a_\epsilon\to0$. After finitely many iterations the bound exceeds the report cap~$q_0$. Hence the infimum is zero for~$V^*=2q_0$. Varying~$q_0$ gives both endpoints and the entire interval~$[2/\gamma,2]$.

\subsection{Competition at Thickness above Two}\label{app:small-competition}

The private branches use the second-price principle of Vickrey~\cite{vickrey1961}. Choose uniformly among the capacity lottery and the following two private trading rules, including a private rule only if the public buyer and seller sets meet its size requirements. With at least two buyers and one seller, post the second-highest bid. Match the highest bidder with the first seller in a fixed order whose ask is at most the posted second-highest bid. With at least two sellers and one buyer, post the second-lowest ask. Match the lowest-asking seller with the first buyer in a fixed order whose bid is at least that price. In either private rule, trade exactly~$\underline q$ units when a match exists and zero otherwise. Break ties by fixed priorities.

In the buyer rule, for fixed rival bids a buyer must beat the highest rival bid (with the specified tie priority) to trade. If they win, that rival bid sets the price, and the sellers' reports determine whether a match exists. The buyer therefore maximizes utility by bidding truthfully, including at a tie where their surplus is zero. Every seller faces a fixed price and receives a fixed allocation upon acceptance, determined by earlier sellers' acceptance. In the seller rule the lowest competing ask determines a winning seller's price and the buyers' reports determine whether that seller trades. Each buyer has a fixed allocation upon acceptance. Every trade is privately balanced and lies within the true target and reported cap. All branches ignore reported quantities and satisfy full IC, both WQIC clauses, and IR for every fixed seed.

Take an allocation attaining~$V^*>2\bar q$. If only one side executes, the capacity lottery gives at least~$\underline q/4$ in expectation by~\eqref{eq:capacity-lottery}. Otherwise at least three users execute, because two users contribute at most~$2\bar q$. If two buyers execute, the second-highest bid is at least the optimal price and some seller's ask is at most that price. The buyer rule therefore matches a full pair. If two sellers execute, the second-lowest ask is at most the optimal price and some buyer bids at least that price, so the seller rule matches a full pair. The applicable rule has probability at least~$1/3$. The mixture thus gives~$\E V\ge\underline q/12$, or a fraction of at least~$1/(12\gamma \tau)$, uniformly at each~$\tau>2$. This completes the proof of Theorem~\ref{thm:small-volume}.

\subsection{One Mechanism across Market Sizes}\label{sec:all-thickness}
Can a single rule combine the positive guarantee above thickness two with the optimal loss rate in large markets? A user might influence which rule applies by changing the reported volume. We certify the choice of rule just as we certified prices. The main rule below uses the finite seed of Appendix~\ref{sec:finite}. The combined rule also uses continuous draws.
\begin{proposition}[A common rule for small and large markets]\label{prop:all-thickness}
There is an auxiliary randomized mechanism satisfying all the per-seed economic properties in Theorem~\ref{thm:economic}. For every fixed $\gamma$ and $\tau>2$, its expected fraction of optimal volume has a strictly positive lower bound over all profiles with $V^*/\bar q=\tau$. When $V^*\ge802\bar q$, it coincides with the main mechanism for every common realization of that mechanism's seed, and hence satisfies~\eqref{eq:upper} on these profiles.
\end{proposition}

\begin{proof}
The number of users on each side determines which pair of rules to combine. Draw a threshold $T$ independently of all reports and both rules' seeds.

\paragraph{Choice of rules.}
With at least two users on each side, use the mixture in Appendix~\ref{app:small-competition} for small markets and the bilateral rule for large ones. Put $X=V^*$ and draw $T$ uniformly from $(400\bar q,800\bar q)$. For each trade $e$ let $X_e=V_e^*$ and $h=2\bar q$.

Otherwise use the pricing side of Appendix~\ref{app:thin}, with one-sided optimum $X=A$, and draw $T$ uniformly from $(8\bar q,12\bar q)$. For small markets draw capacity $c$ uniformly from $(0,\min\{x_0,\bar q\})$ for buyers or $(0,\bar q)$ for sellers. At the corresponding pool price, allocate the accepting priority prefix up to $c$ using reported quantities. For large markets use the one-sided rule. Here $e$ is one user's quota before the return trade, $X_e=A_{-i}$ omits that user on the fixed pricing side, and $h=\bar q$. The empty market executes zero.

\paragraph{Certifying the choice.}
Use the small-market rule if $X\le T$ and the main rule otherwise. After its usual tests, retain $e$ only if
\[
 X_e+h\le T\quad\text{under the small-market rule},\qquad
 X_e>T\quad\text{under the main rule}.
\]
Discard rejected trades without rematching. In the one-sided case, base the return trade on the retained total. This preserves feasibility, uniform pricing and IR, since private matches remain balanced and net pool trade can only move toward zero.

Fix all random draws and the other reports. For every report by the users in $e$, $X_e\le X\le X_e+h$ by Lemma~\ref{lem:certificate}'s volume argument or the one-user capacity bound. Thus a passing test fixes the rule under every deviation by either user. The extra test omits the limits and quantities of all users in $e$. Thus the argument for each incident trade in Appendix~\ref{app:validity} still applies to the bilateral main rule. Under the capacity lottery, accepting a fixed price gives the same incident matches at the projected quantities. In a second-price trade, a bidder who wins faces the same rival price and the same first accepting counterparty whenever they win. On the opposite side, both the winner and price are fixed. A rejected pair is never replaced, and a tie at the truthful limit yields zero surplus. Thus the extra test preserves these threshold incentives. At a fixed limit, changing a user's quantity report cannot change their own allocation under the filtered bilateral small-market rule.

In both one-sided rules each pricing-side user's extra threshold test is independent of their report and removing other quotas leaves their own unchanged. Hence the fixed offer and quantity monotonicity persist. The return side faces a price and capacity set by the pricing side alone. This proves both WQIC conditions in all cases.

\paragraph{Volume.}
If $T\ge X+h$, every small-market trade survives. If $T<X-h$, every main-rule trade survives. These events are independent of the rules' seeds. For the bilateral case, let $f(\tau)=[\tau-c_*\sqrt\tau-15]_+$. At $\tau>2$,
\[
 \frac{\E V}{\bar q}\ge
 \frac{\Prb(T\ge V^*+2\bar q)}{12\gamma}
 +\Prb(T<V^*-2\bar q)f(\tau).
\]
The first term is positive for $\tau<798$ and the second for $\tau>402$. For $\tau\ge802$ the main rule always survives intact.

In the one-sided case $A\ge(\tau-2)\bar q>0$. Every draw $c<\min\{A,\bar q\}$ can be filled, since its price is at least as favorable as an optimal one-sided price. Integrating gives expected primary volume at least $\min\{A,\bar q\}^2/(2\bar q)$ for the small-market rule. The main rule gives at least $A-2\sqrt{\bar q A}-7\bar q/4$ by Appendix~\ref{sec:finite}. For $A\le7\bar q$ or $A\ge13\bar q$ the corresponding rule always survives. For $7\bar q<A<13\bar q$ the two events have combined probability at least $1/2$. Each event of positive probability gives conditional expected volume at least $\bar q/2$, since $T<A-\bar q$ requires $A>9\bar q$. Hence
\[
\frac{\E V}{\bar q}\ge
\max\left\{\tfrac14\min\{(\tau-2)^2,1\},[\tau-2\sqrt\tau-8]_+\right\}
\qquad(\tau>2).
\]
The second bound is zero for $\tau\le15$. Above this threshold it follows from $(\tau-2)\bar q\le A\le\tau\bar q$, since at $A\ge13\bar q$ the entire main-rule outcome survives, including the return trade. Taking the smaller of the two branches' bounds and dividing by $\tau$ proves the claim.
\end{proof}

For $0<\tau<2/\gamma$, the chosen pricing side may have $A=0<V^*$. The guarantee in that range uses the separate lottery of Appendix~\ref{app:capacity-lottery}.

The combined rule also breaks the zero-volume equilibrium of Appendix~\ref{app:true-volume} in expectation. A truthful buyer deviation gives $V^*\le2\bar q$, so all small-market tests pass. With positive probability the lottery offers this buyer $0<c<\min\{x_0/2,\underline q\}$ at a price in $(\rho,2\rho)$. The buyer earns positive surplus then and never loses by IR.

\section{Proof of the Computational Guarantee}\label{app:algorithm}
We first evaluate Algorithm~\ref{alg:mechanism} for a given seed, counting operations and comparisons in the ordered field generated by the inputs, the seed and $\sqrt s,\sqrt2$. We then prove that a finite distribution of seeds suffices for Theorem~\ref{thm:time}.

\subsection{Pricing Queries}\label{app:range-query}

Algorithm~\ref{alg:fast} implements \textsc{Pricing} on $R_{-A}$ as $\textsc{Query}(A)$. Use $A=\varnothing$ initially and $A=E(e)$ for trade $e$. For arrays $\mathcal X=P$ (unweighted) or $W$ (weighted), $\mathcal I_{\mathcal X}(A)$ lists the ranges and subtractions from Section~\ref{sec:exact-prices}. \textsc{Round} applies~\eqref{eq:body-rounding} to the remaining orders with the same seed. \textsc{FirstPrice} implements the tie rule described below.
\Needspace{21\baselineskip}
\begin{algorithm}[!htbp]
\caption{Pricing query after deleting $A$}\label{alg:fast}
\small
\begin{algorithmic}[1]
\Function{Query}{$A$}
  \State $(v,\cdot)\gets\Call{GridMax}{P,A,0}$
  \State \textbf{if} $v\le64\bar q$ \textbf{then} \Return $(\rho,(v))$
  \State $(C,L,\Delta,\iota,\delta)\gets\Call{Round}{R_{-A},v,s,U,\xi}$
  \State $(J_*,k_*)\gets\Call{GridMax}{W,A,\delta}$
  \State $\pi\gets\Call{FirstPrice}{A,\delta,J_*,k_*}$
  \State \Return $(\pi,(v,C,L,\Delta,\iota))$
\EndFunction
\Function{GridMax}{$\mathcal X,A,\eta$}
  \State $(z_*,k_*)\gets(-\infty,\infty)$
  \For{$(I,\alpha,\beta)\in\mathcal I_{\mathcal X}(A)$}
    \State $(z,k)\gets\Call{RangeMax}{\mathcal X,I,\eta+\alpha-\beta}$
    \State $z\gets z-\alpha-\beta$
    \State \textbf{if} $z>z_*\lor(z=z_*\land k<k_*)$ \textbf{then} $(z_*,k_*)\gets(z,k)$
  \EndFor
  \State \Return $(z_*,k_*)$
\EndFunction
\end{algorithmic}
\end{algorithm}

\FloatBarrier

\begin{lemma}[Range maximum for a given adjustment]\label{lem:rmq}
After linear preprocessing of the sorted arrays, the maximum of $g_k(\eta)$ on any index interval, and its earliest attaining index, can be returned in $O(\log(N+1))$ operations using linear storage.
\end{lemma}
\begin{proof}
Use the three ranges in Section~\ref{sec:algorithm}. Binary search for the first $\ell_k\le\eta$ and the first $r_k<\eta$ within the query interval, using the index past its end if necessary. On the left, $C_k$ attains its maximum at the right endpoint, and a second search finds the first tie. On the right, take the left endpoint. In the middle, query a segment tree for the largest $(A_k,-k)$. The tree takes linear time to build. Comparing the answers from the nonempty ranges gives the result.
\end{proof}

\paragraph{Deletion queries.}
Sort $0,\rho,y_0/\varepsilon,y_0/(x_0+H)$ and the limits. In one sweep store both sets of arrays from Section~\ref{sec:exact-prices} and the accepting totals on each open interval. At zero use $a=0,c_c=H$. Deletion leaves the grid valid, since the removed limits merely subdivide intervals. Split at the seller's ask and just after the buyer's bid, keeping their common price as a singleton if the limits coincide. Use only the relevant split for a pool trade.

Subtract the deleted users' signed contributions from the stored imbalance to obtain $C$. For $V^*>64\bar q$, the bounds $V^*\le N\bar q$, $1\le s<2$ leave $O(\log(N+1))$ possible scale intervals. Also $|C|\le4N\bar q$ and $\Delta>4\sqrt{32}\bar q$ give $|\iota|\le N+2$. Precompute the powers of two and use binary search to recover both indices in~\eqref{eq:body-rounding} by exact comparisons.

\subsection{Smallest-Price Tie Breaking}\label{app:interior-price}
The full-axis maximum value equals $J_*$. Its smallest maximizing price may precede $p_{k_*}$ only in the immediately preceding interval, and only if that interval lies above $\rho$. Below $\rho$, monotonic decrease and weak acceptance would make the left grid endpoint a maximizer; above $\rho$, monotonic increase would make the right endpoint a maximizer. Both facts exclude every earlier interval.

Perform the following correction only when $k_*>0$ and $p_{k_*-1}\ge\rho$. Let $d_{\rm int},s_{\rm int}$ be surviving weighted quantities in that preceding open interval, obtained from the stored totals immediately to the right of $p_{k_*-1}$ with the same endpoint subtractions. On it,
\begin{equation}
J(p)=\min\{d_{\rm int}+s_{\rm int},2d_{\rm int}-\delta,2s_{\rm int}+a_c(p)+\delta\}\,.
\end{equation}
Set $t=J_*-2s_{\rm int}-\delta$. Evaluate $r=y_0/(x_0-t)$ only if $0<t\le x_0-\varepsilon$. Replace $p_{k_*}$ by $r$ precisely when
\begin{equation}\label{eq:root-test}
J_*\le\min\{d_{\rm int}+s_{\rm int},2d_{\rm int}-\delta\},\quad 0<t\le x_0-\varepsilon,
\quad p_{k_*-1}<r<p_{k_*}\,.
\end{equation}
This is exactly the first point where the increasing last branch reaches $J_*$. If the test fails, the grid answer is already the smallest maximizer. Roots at endpoints stay with the grid rule. All quantities and comparisons are exact, including zero scores, all-zero weights, and tied limit prices.

\paragraph{Total cost.}
Sorting takes $O(N\log(N+1))$ operations. Each of the $O(N)$ tentative trades requires a constant number of logarithmic queries and constant time for certification. The arrays, trees, priority orders and trades use $O(N)$ records. Summing retained quantities, computing payments and updating reserves takes linear time.

\subsection{One-Sided Pricing}\label{app:thin-search}
The empty and fixed-price cases take at most two priority scans. For the grid in Appendix~\ref{app:thin}, write $w_i(j)$ for user $i$'s accepting quantity at the next price, zero if that node is absent. Put $D_j=\sum_iw_i(j)$ and $M_j=\max_iw_i(j)$ on the pricing side. Deleting a user maximizing $w_i(j)$ leaves the least accepting quantity, so
\[
 j_*=\min\{j:g_j<C_{\max},\ D_j-M_j<g_j\}.
\]
Each remaining total decreases weakly with $j$, as does their minimum $D_j-M_j$, while $g_j$ increases. Search first for the last existing node up to $K=2N+4$, then for the first failure in this range. Node $1$ exists. At the true last node the next total is zero, and if the grid continues beyond $K$, then $g_K>N\bar q$. Use the actual next node whenever it exists, including $K+1$.

Since no earlier test failed, keep user $i$'s original quota exactly when $D_{j_*}-w_i(j_*)<g_{j_*}$. Each binary search step takes one scan. Computing the quotas at the current price, filtering and allocating the return trade take linear time, giving the same time and space bounds as above.

\subsection{Finite Randomness}\label{sec:finite}
Theorem~\ref{thm:time} requires the same guarantees as Algorithm~\ref{alg:mechanism}. We change only the distribution of the seed. Theorem~\ref{thm:economic} holds for every seed, so it remains to check the expected volume.

For $N\ge1$, let $m$ and $m_K$ be the least powers of two with $m\ge8(N+1)$ and $m_K\ge N^2(N+1)$. Divide each of $[0,1]$ and $[1,2]$ into $m$ equal intervals. Draw $U,\phi$ uniformly from the first grid of midpoints and $s$ from the second, also uniformly. Keep the fair bits $\xi_i$. For priority, sort each side by independent uniform keys in $\{0,\ldots,m_K-1\}$, breaking ties by public labels. All draws are independent and use $O(N\log(N+1))$ bits in total.

\paragraph{One-sided pricing.}
A grid of $m$ midpoints assigns an interval of length $a$ probability at most $a+1/m$, including either endpoint. In Appendix~\ref{app:thin}, the exceptional phases lie in the projection of one interval $\mathcal I$ modulo one, hence in at most two intervals. For $A\ge4\bar q$, replacing $|\mathcal I|$ by $|\mathcal I|+2/m$ in the loss bound costs at most $2A/m\le\bar q/2$. Thus expected volume on the pricing side is at least $A-2\sqrt{\bar q A}-7\bar q/4$, also valid by nonnegativity for $A<4\bar q$. Since $V^*-2\bar q\le A\le V^*$, this implies~\eqref{eq:upper}.

\paragraph{Bilateral pricing.}
Write $\tau=V^*/\bar q$. For $\tau\le196$ the lower bound in~\eqref{eq:upper} is zero. Otherwise we revisit the two losses in Appendix~\ref{app:upper}, first with uniform priority permutations. Pairing each $U$ with $U+1/2$ modulo one gives $\E_U[2|\delta|]=\Delta/2$ as before, since the two distances to the nearest grid point sum to $\Delta$. Thus~\eqref{eq:price-loss} still holds. In this bound and the adjustment to~\eqref{eq:retention} below, we average over the new law of $s$ without conditioning on the good events.

For the scale event $G_r^c$, some $s2^j$ must lie in $[\tau-2,\tau+2]$. Let $d$ be the largest power of two at most $\tau+2$. The allowed $s$ lie in at most two intervals of total length $4/d$ if $d\le\tau-2$, and $1+(6-\tau)/d$ otherwise, by dividing the interval by $d$ and $d/2$ and intersecting with $[1,2)$. Both lengths are at most $8/\tau$. Thus $\Prb(G_r^c)\le8/\tau+2/m$.

Conditional on the bits and scale, $r$ in Lemma~\ref{lem:neighbor-budget} is uniform on a translate of the equally spaced grid modulo one. Each of the two neighboring-center strips and each of the two strips for $G_c^c$ gains at most $1/m$ in probability. In~\eqref{eq:retention-point} the neighbor term counts twice. Relative to~\eqref{eq:retention}, the additional loss is therefore at most $2\bar q+(2+4+2)V^*/m$. Coupling the priority keys to independent uniform draws on $[0,1)$ by rounding down to $m_K$ bins changes the order only on a collision, at cost at most $V^*\binom N2/m_K\le\bar q/2$.

The average over scales absorbs this extra cost. Put $u=L/V^*$ and $f(u)=2\sqrt u+3/\sqrt u$, so $\Delta/2+12\bar q V^*/\Delta=\sqrt{\bar q V^*}f(u)$. Write $\tau=2^k\theta$, $1\le\theta<2$. Then $u=s/\theta$ for $s\le\theta$ and $u=s/(2\theta)$ otherwise. The midpoint rule integrates these linear pieces exactly except possibly on the cell containing $\theta$. Since $1/2\le u\le1$,
\[
 \E u\ge\int_1^\theta\frac{s}{\theta}\,ds+\int_\theta^2\frac{s}{2\theta}\,ds-\frac1{2m}
 =\frac\theta4+\frac1{2\theta}-\frac1{2m}\ge\frac1{\sqrt2}-\frac1{2m}.
\]
Convexity bounds $f$ by its chord on $[1/2,1]$. Since $m\ge40$,
\[
 \E f(u)\le4\sqrt2-(8\sqrt2-10)(\E u-1/2)\le4\sqrt2-1/4.
\]
The saving $\sqrt{\bar q V^*}/4$ exceeds $7\bar q/2$, which covers all three extra costs since $8V^*/m\le\bar q$. This proves~\eqref{eq:upper} with the original constants.

\subsection{Bit Complexity}\label{app:bit-complexity}
For rational inputs and the finite seed of Appendix~\ref{sec:finite}, let $L_{\rm in}$ bound the bit length of each numerator and denominator and set $B=(N+1)L_{\rm in}+\lceil\log_2(N+2)\rceil$. Each key, grid draw and queried index uses $O(\log(N+2))$ bits. The one-sided computations are rational. In the bilateral rule, $\Delta=4\bar q\sqrt{s2^j}$ puts every finite arithmetic value in $\mathbb Q(\sqrt s,\sqrt2)$, of degree at most four.

All field coordinates have $O(B)$ bits. Quantity sums share the product of the input quantity denominators. Each query selects stored entries and uses fixed-depth expressions in these sums, the inputs and the seed. No query reuses a previous query's computed price. All trades clear at one price. Their lengths are differences of quantity prefixes except for at most one partial pool allocation. In the one-sided rule each of the two priority scans likewise introduces at most one partial allocation. Hence summing retained quantities and computing payments and reserves adds only constantly many factors to the common denominator.

If $s$ or $2s$ is a rational square, use the basis $1,\sqrt2$. Otherwise use $1,\sqrt s,\sqrt2,\sqrt{2s}$. Division solves a linear system of dimension at most four. For $a+b\sqrt d$ with opposite-signed terms, compare $a^2$ and $db^2$ in the base field. Recursion has depth at most two and detects exact ties. With standard quadratic-time integer arithmetic, including gcd and integer square root for the square tests, each operation costs $O(B^2)$ bit operations. The total is $O((N+1)\log(N+2)B^2)$ bit operations and $O((N+1)B)$ bits of storage.

\end{document}